\pdfoutput=1
\PassOptionsToPackage{unicode}{hyperref}
\PassOptionsToPackage{hyphens}{url}
\documentclass[
  11pt,
]{article}
\usepackage{amsmath,amssymb}
\usepackage{setspace}
\usepackage[T1]{fontenc}
\usepackage[utf8]{inputenc}
\usepackage{textcomp} 
\usepackage{lmodern}
\DeclareUnicodeCharacter{2212}{\ensuremath{-}}
\DeclareUnicodeCharacter{2020}{\ensuremath{\dagger}}
\DeclareUnicodeCharacter{25AB}{\ensuremath{\square}}
\DeclareUnicodeCharacter{2191}{\ensuremath{\uparrow}}
\DeclareUnicodeCharacter{2193}{\ensuremath{\downarrow}}
\DeclareUnicodeCharacter{00D7}{\ensuremath{\times}}
\DeclareUnicodeCharacter{221E}{\ensuremath{\infty}}
\DeclareUnicodeCharacter{03BA}{\ensuremath{\kappa}}
\usepackage{lmodern}
\IfFileExists{upquote.sty}{\usepackage{upquote}}{}
\IfFileExists{microtype.sty}{
  \usepackage[]{microtype}
  \UseMicrotypeSet[protrusion]{basicmath} 
}{}
\makeatletter
\@ifundefined{KOMAClassName}{
  \IfFileExists{parskip.sty}{%
    \usepackage{parskip}
  }{
    \setlength{\parindent}{0pt}
    \setlength{\parskip}{6pt plus 2pt minus 1pt}}
}{
  \KOMAoptions{parskip=half}}
\makeatother
\usepackage{xcolor}
\usepackage{tikz}
\usetikzlibrary{arrows.meta,calc}
\usepackage[margin=1in]{geometry}
\usepackage{longtable,booktabs,array}
\usepackage{calc} 
\usepackage{etoolbox}
\makeatletter
\patchcmd\longtable{\par}{\if@noskipsec\mbox{}\fi\par}{}{}
\makeatother
\IfFileExists{footnotehyper.sty}{\usepackage{footnotehyper}}{\usepackage{footnote}}
\makesavenoteenv{longtable}
\usepackage{graphicx}
\makeatletter
\def\maxwidth{\ifdim\Gin@nat@width>\linewidth\linewidth\else\Gin@nat@width\fi}
\def\maxheight{\ifdim\Gin@nat@height>\textheight\textheight\else\Gin@nat@height\fi}
\makeatother
\setkeys{Gin}{width=\maxwidth,height=\maxheight,keepaspectratio}
\makeatletter
\def\fps@figure{htbp}
\makeatother
\providecommand{\tightlist}{%
  \setlength{\itemsep}{0pt}\setlength{\parskip}{0pt}}
\usepackage{needspace}
\IfFileExists{bookmark.sty}{\usepackage{bookmark}}{\usepackage{hyperref}}
\IfFileExists{xurl.sty}{\usepackage{xurl}}{} 
\hypersetup{
  pdftitle={Treatment Effect Identification When the Transformation Is Unknown: Generalized Difference-in-Differences over the Box--Cox Family},
  pdfauthor={Keunkwan Ryu},
  hidelinks,
  pdfcreator={LaTeX via pandoc}}

\title{Treatment Effect Identification When the Transformation Is
Unknown: Generalized Difference-in-Differences over the Box--Cox Family}
\author{Keunkwan Ryu\footnote{Department of Economics, Seoul National
  University. Email: ryu@snu.ac.kr. \raggedright Python and R code for the methods in this paper is available at \url{https://github.com/Keunkwan/GDD}, archived at \url{https://doi.org/10.5281/zenodo.24765218}. Python: \texttt{pip install \textquotedbl{}git+https://github.com/Keunkwan/GDD.git\#subdirectory=python\textquotedbl{}}. R: \texttt{remotes::install\_github(\textquotedbl{}Keunkwan/GDD\textquotedbl{}, subdir = \textquotedbl{}R/gdd\textquotedbl{})}.}}
\date{This version: December 2026 (v1.10)}

\begin{document}
\maketitle

\setstretch{1.3}
\hypertarget{abstract}{%
\subsection{Abstract}\label{abstract}}

Difference-in-differences rests on parallel trends, an assumption under
a particular transformation of the outcome, and which transformation is
right is rarely known. Applied work nonetheless fixes one, assumes
parallel trends and measures the effect under the chosen transformation.
A wrong choice of transformation can itself make parallel trends fail.
This paper identifies the treatment effect without fixing a
transformation, while allowing parallel trends to fail. It builds on
Generalized Difference-in-Differences (GDD), which extends Honest DiD:
the hidden bias, the interaction the treated cell would show without
treatment, is assumed to be at most a multiple of the largest placebo,
the largest interaction in the cells without treatment, and the data
give a lower confidence bound for the largest multiple at which the sign
of the effect survives. If the sign is common to the Box--Cox
transformations from the log to the level, as stochastic dominance or
single crossing ensures, the hidden bias need be assumed to be at most
that multiple of the largest placebo only at the most favorable
transformation in a set fixed in advance, which need not be known. The
sign is then supported whenever the smallest bound over the set exceeds
the assumed multiple. A minimum proportional effect needs no new tool.
It suffices to divide the treated outcomes after treatment by the factor
that expresses a minimum proportional effect: under every Box--Cox
transformation, and in any units, this turns the question whether the
effect reaches that size into a question about the sign, and the same
tool applies. Simulations and two applications illustrate the method.

\textbf{Keywords:} difference-in-differences; parallel trends; Box--Cox
transformation; treatment effect; unit invariance; Honest DiD;
Generalized Difference-in-Differences; sensitivity analysis

\textbf{JEL classifications:} C21; C23; C52

\newpage

\hypertarget{introduction}{%
\subsection{1. Introduction}\label{introduction}}

Difference-in-differences is now among the most used research designs
in economics. Almost a quarter of NBER working papers in applied
microeconomics mention it (Currie, Kleven and Zwiers, 2020). Its use
has kept growing since, faster than regression discontinuity and
instrumental variables (Goldsmith-Pinkham, 2026). Among 684 articles in
25 leading journals that use experiments or quasi-experiments, 241 use
it (Brodeur, Cook and Heyes, 2020). A choice made silently in most of
these studies is the subject of this paper.

Difference-in-differences identifies a treatment effect by comparing
changes, and its key identifying assumption is parallel trends: without
treatment, the treated and comparison groups would have changed alike.
Whether parallel trends holds, however, depends on the transformation of
the outcome. Suppose one group's outcome rises from 100 to 110 and
another's from 50 to 55. Both rise by 10 percent, so their trends are
parallel in logs, but not in levels. Roth and Sant'Anna (2023) show that
parallel trends holds after every strictly monotone transformation
essentially only when the population can be split into a part in which
the assignment of units to the treated and comparison groups is as good
as random and a part in which the distribution of the untreated outcome
is stable over time. In most applications, parallel trends is tied to a
transformation. Put simply, outside these two special cases parallel trends cannot hold in levels and in logs at once: choosing a transformation is choosing which parallel trends to assume.

Conventional difference-in-differences makes two choices at once: it
fixes a transformation and assumes parallel trends under it. It then
measures the treatment effect under that transformation, relying on
parallel trends. The two are rarely justified together: if the
transformation chosen is less favorable than another, parallel trends
fails under it. Choosing the transformation and assuming parallel trends
therefore form a single integrated decision, not two separate ones. A
less favorable transformation creates spurious interactions across the
design, so whether parallel trends holds cannot be judged apart from the
transformation under which it is stated. This paper addresses both at
once within the Box--Cox transformation family. It does not require
knowing which transformation is right within the family.

Generalized Difference-in-Differences (GDD; Ryu, 2026a), building on
Honest DiD (Rambachan and Roth, 2023), measures failures of parallel
trends of any origin by one common yardstick, the largest placebo. A
placebo is an interaction estimated in a cell where no treatment is
present. The hidden bias is the departure from parallel trends of the
counterfactual untreated outcome in the treated group after treatment.
GDD asks how large it may be, as a multiple of this yardstick, while the
sign of the treatment effect remains identified. The answer is the
treatment interaction in absolute value divided by the largest placebo,
the multiplier \(M_{B}\). The treatment interaction is the sum, signs
included, of the treatment effect and the hidden bias. If the hidden
bias is smaller in absolute value than \(M_{B}\) times the largest
placebo, the treatment effect therefore has the sign of the treatment
interaction. In practice \(M_{B}\) must be estimated, so GDD reports a
one-sided lower confidence bound for it. With the stated confidence, the
sign is then identified for any hidden bias below the bound times the
largest placebo. This paper shows how to use the bound when it is
unknown under which transformation parallel trends holds most favorably,
and further how the same bound identifies a minimum proportional effect.

Since a treatment has costs, what matters for a decision is often not
whether the effect is nonzero but whether it exceeds a threshold set in
advance. Such a threshold is most naturally proportional: benefits
usually scale with the level of the outcome, and policy is debated in
percentages. This paper states effects in percentage terms throughout,
so that a claim is expressed by the same proportional factor whichever
transformation is right. Within the Box--Cox family this question needs
no new tool. The Box--Cox family is in effect the only family of
transformations under which a change in the units of the outcome leaves
a proportional treatment effect entirely unchanged. A change of units
alters the effect measured under a transformation only by a factor that
the new units themselves imply. Once the units are taken into account,
the proportional effect remains the same. Dividing the treated group's
post-treatment outcomes by, say, 1.05 then turns the question whether
treatment raised the outcome by at least 5 percent into a question about
the sign, which the same tool answers unchanged.

The argument has five steps. The first three concern the population, the
fourth the data, and the fifth carries the result from the sign to a
minimum proportional effect. First, the treatment effect has the same
sign under every Box--Cox transformation from the log to the level under
either of two conditions on the treated and untreated outcome
distributions: stochastic dominance, or a single crossing of the two
distributions. The single crossing condition needs, in addition, that
the average treatment effect have a common sign at the log and the
level. Second, we assume that a set of transformations is fixed in
advance, for example the log, the square root and the level, and that
under at least one of them the hidden bias is at most \(M_{0}\) times
the largest placebo under that transformation. Here \(M_{0}\) is the
analyst's judgment, a multiple she finds plausible. We call the anchor
the transformation under which the hidden bias is smallest relative to
the largest placebo. Which member of the set is the anchor need not be
known. Third, if \(M_{B}\) at the anchor exceeds \(M_{0}\), the sign is
identified there, and hence under every transformation.

Fourth, \(M_{0}\) is a judgment, but \(M_{B}\) must be estimated. The
comparison is therefore made at the anchor between \(M_{0}\) and the
lower confidence bound for \(M_{B}\). The anchor is unknown, but its
bound is at least the smallest of the lower confidence bounds over the
set. If this smallest bound exceeds \(M_{0}\), then so does the bound at
the anchor, and the sign is supported with the stated confidence. No
single transformation has to be chosen, and no adjustment for the number
of transformations is needed, which makes inference simpler. Fifth, the
same holds for a minimum proportional effect: after the treated outcomes
are divided by the factor that expresses it, the first four steps apply
as they stand, with the condition of the first step now stated for the
treated outcomes so divided.

To sum up, if the sign of the treatment effect is common across
transformations, and the hidden bias is bounded only at an unknown, most
favorable transformation, a smallest lower confidence bound above
\(M_{0}\) supports the sign with the stated confidence without choosing
that transformation and without adjusting for multiple comparisons. The
same tool identifies any minimum proportional effect fixed in advance,
once the treated outcomes after treatment are divided by the factor that
expresses it. The paper presents the method for the sign first and then
shows that it carries over to a minimum proportional effect.

As in Honest DiD (Rambachan and Roth, 2023), the multiple \(M_{0}\) is a
judgment that the data cannot test; what changes is the transformation
the judgment is about. Suppose an analyst believes that parallel trends
holds well either in logs or in levels but cannot say which. At a fixed
transformation she must pick one and defend a multiple for it, at the
risk of having picked the less favorable one. Here she need only defend
a small multiple for whichever of the two is more favorable. The bar is
thus lower, because the assumption restricts only the most favorable
member of the set. The test, in return, is harder, because the bar must
be cleared by the smallest of the lower confidence bounds.

Existing methods, Honest DiD included, work under one transformation
fixed in advance, and the literature has noted that this choice matters
but has offered few explicit remedies. The choice is not forced by the
need to measure the size of the effect, which can be restated
approximately as a percentage under any transformation. What it fixes is
the transformation under which parallel trends is assumed. Appendix A
shows what fixing a less favorable one costs, and how that cost is
limited when the treated cell lies closer to the base cell than the
placebo cells do.

Two classic applications illustrate the approach. In California's
Proposition 99 (Abadie, Diamond and Hainmueller, 2010), the donor states
are split into two control groups. Either can serve as the base for
measuring changes, and we call each such assignment a coding of the
control groups. The fall in cigarette sales is supported under every
transformation from the log to the level and under both codings, and so
is a minimum fall fixed in advance.\footnote{Because California is the
  only treated state, the cluster-robust bounds are likely too high and
  the resulting claim too strong. Section 6.2 takes up this
  qualification.} In Card and Krueger's (1994) study of New Jersey's
minimum wage, the evidence is much weaker: the rise in employment is
supported only under one coding, and a minimum proportional rise hardly
at all.

This paper makes four contributions to the literature. First, it treats
the transformation and parallel trends as one integrated problem and
offers inference robust to both. It does not require knowing the
transformation, and it allows parallel trends to fail. It thus extends
the sensitivity analysis of Honest DiD and GDD from a fixed
transformation to a family of transformations. Second, it shows that the
Box--Cox family is in effect the only family under which a change of
units leaves a proportional effect unchanged, so that effects stated in
percentage terms are expressed by the same factor whichever
transformation is right. Third, it identifies a minimum proportional
effect fixed in advance with the same tool that identifies the sign: one
only needs to divide the treated outcomes after treatment by the factor
that expresses it. Fourth, it replaces informal robustness checks across
transformations, and the joint inference that a specification curve over
them would call for, by a single procedure that needs no adjustment.

Section 2 reviews the related literature. Section 3 summarizes GDD,
introduces the Box--Cox family and its invariance to measurement units,
and shows when the sign of the treatment effect is common across
transformations. Section 4 gives the main result for the sign: with the
stated confidence, the smallest lower confidence bound over the set lies
below the multiplier (\(M_{B}\)) at the anchor, so the sign is supported
when it exceeds the multiple (\(M_{0}\)) assumed under the anchor.
Section 5 carries the result to a minimum proportional effect. Section 6
reports a Monte Carlo study and the two illustrations. Section 7
recommends a practice and concludes. Appendix A gives the analysis at
one fixed transformation, Appendix B the details of the Monte Carlo
design, and Appendix C the proofs.

\hypertarget{related-literature}{%
\subsection{2. Related Literature}\label{related-literature}}

Difference-in-differences rests on parallel trends, an assumption about
the untreated outcome of the treated group after treatment, which no
data can check directly. Applied work leans on parallel pre-treatment
trends. Yet parallel pre-trends are neither necessary nor sufficient for
parallel counterfactual trends, and a failure to reject differential
pre-trends is not evidence that parallel trends holds (Kahn-Lang and
Lang, 2020). Tests of pre-trends have limited power, and conditioning on
passing them distorts the estimates and their confidence intervals
(Roth, 2022).

Standard applications also rest on assumptions that are often not
explicitly stated, and each has its limits. Parallel trends is stated
under one transformation, yet parallel trends in levels and parallel
trends in logs are different assumptions, and the choice of functional
form needs a justification of its own (Kahn-Lang and Lang, 2020).
Changes-in-changes (Athey and Imbens, 2006) avoids the choice by
replacing parallel trends with an assumption invariant to monotone
transformations. It does so at the price of other structural
assumptions: outcomes increase in a single unobservable whose
distribution within each group does not change over time. This paper
stays with the comparison of trends but does not assume them parallel.
It bounds their failure by a multiple of the largest placebo under each
transformation and reports how the conclusion varies across
transformations. The comparison group is often a single pooled control
group, which hides whether the trend attributed to ``the controls''
depends on which controls were used, a doubt that pre-trends alone
cannot address. With staggered adoption, a single coefficient aggregates
multiple heterogeneous effects: two-way fixed-effects regressions then
compare later-treated with earlier-treated units and can even give some
effects negative weights (Goodman-Bacon, 2021; de Chaisemartin and
D'Haultfœuille, 2020). Estimators robust to heterogeneous effects
(Callaway and Sant'Anna, 2021; Sun and Abraham, 2021; Borusyak, Jaravel
and Spiess, 2024) remove that problem, but they still state parallel
trends, cohort by cohort, under a given transformation. Inference adds
its own difficulties when outcomes are serially correlated or when few
units are treated (Bertrand, Duflo and Mullainathan, 2004; Conley and
Taber, 2011).

Whether a treatment effect is additive or proportional has so far been
settled by model specification. Ciani and Fisher (2019) argue that the
researcher should first decide whether the time trend is more plausibly
additive or multiplicative. If it is multiplicative, they recommend an
exponential model estimated by Poisson pseudo maximum likelihood rather
than least squares on the log. The reason goes back to Santos Silva and
Tenreyro (2006): the mean of the log moves apart from the log of the
mean whenever the spread of the outcome differs across groups or
periods, so least squares on the log can misstate a proportional change
in the mean. Wooldridge (2023) states parallel trends for an index and
identifies average treatment effects on the treated with nonlinear
means, such as an exponential mean. In this paper the log end of the
family compares means of logs, that is, geometric means. The
proportional change in the arithmetic mean that Poisson pseudo maximum
likelihood estimates is a different target, and the profile here does
not include it. With zeros in the outcome, Chen and
Roth (2024) show that transformations defined at zero, such as
\(\log(1 + y)\), make the effect depend on the units of the outcome;
Mullahy and Norton (2024) also show that transformed regressions give
marginal effects that hinge on an extra parameter chosen by the analyst,
such as the constant added before taking the log. Each of these fixes
the model before the analysis. This paper does not. After stating the
treatment effects in proportional terms, expressed by the same factor
under every Box--Cox transformation, it identifies them without fixing
which transformation carries parallel trends. A claim that the effect is
at least a given proportion then holds at once for the ratio of
geometric means, the ratio of arithmetic means and every power mean of
order between zero and one.

A related literature on sensitivity analysis gives up exact parallel
trends and asks how far it may fail. Manski and Pepper (2018) bound the
variation of outcomes over time and space and report the conclusions
that survive under bounds of different tightness. Honest DiD (Rambachan
and Roth, 2023) bounds the post-treatment failure of parallel trends by
a multiple of the pre-treatment failure, or limits how much the slope of
the failure may change from one period to the next, and reports robust
confidence sets and the breakdown value. Within the GDD framework, Ryu
(2026a) measures the failure by placebos on both the group and the
period axis of a 3-by-3 design and reports a lower confidence bound for
the multiplier \(M_{B}\), the threshold up to which the sign remains
identified; Ryu (2026b) applies GDD to published studies. These methods
make the failure of parallel trends explicit, but each still works under
one fixed transformation chosen before the analysis begins.

Synthetic control (Abadie, Diamond and Hainmueller, 2010, 2015) takes a
different route to the comparison group. Instead of using the control
units one by one or as a collection, it combines them into a single
comparison unit, a weighted average of donors chosen to match the
treated unit before treatment. The method has its own difficulties
(Abadie, 2021): it needs a close pre-treatment fit over a pre-treatment
period long enough that the fit is not overfitting, and the many choices
of predictors leave room for specification searching (Ferman, Pinto and
Possebom, 2020). Augmented synthetic control (Ben-Michael, Feller and
Rothstein, 2021) corrects for an imperfect pre-treatment fit: an outcome
model predicts how much of the post-treatment gap the imperfect fit
alone would produce, and this predicted part is subtracted from the
estimated effect. Synthetic difference-in-differences (Arkhangelsky et al.,
2021) chooses weights for both units and periods. The unit weights make
a weighted average of the control units move in parallel with the
treated units before treatment. The period weights make a weighted
average of the pre-treatment periods match the post-treatment average of
the control units up to a constant. Then, in a two-way fixed-effects
regression, each observation is weighted by the product of its unit
weight and its period weight. This amounts to a
difference-in-differences in a two-by-two table: the treated units
against the weighted control units, and the post-treatment periods
against the weighted pre-treatment periods. The fixed effects absorb the
remaining differences in levels, so the unit-by-period interaction is
expected to reflect the treatment effect better, and a failure of
parallel trends less, than in an unweighted difference-in-differences.

Synthetic control and its extensions share one feature with the methods
above: their weights are fitted to outcomes under a given
transformation, so they too depend on the transformation. Ryu (2026d)
brings synthetic control into GDD. Weights fitted to all the
pre-treatment years make the synthetic control track the treated unit
before treatment by construction, so the placebos look smaller than they
really are; Ryu (2026d) proposes to fit the weights in a way that leaves
the placebos unaffected by the fitting.

Specification curve analysis (Simonsohn, Simmons and Nelson, 2020)
starts from the observation that results hinge on analytical decisions
that are defensible but arbitrary. It identifies the set of reasonable
specifications, displays the results for all of them, and conducts joint
statistical inference across them. Varying the transformation, as this
paper does, is also a form of specification analysis, and the resulting
bound profile is a specification curve along the transformation axis.
This paper and specification curve analysis differ in how inference is
drawn. Unlike specification curve analysis, the approach here needs no
joint inference: all transformations share one sign, and the argument
uses only the bound under the anchor. Inference over the whole set is
thus as simple as inference under a single transformation.

\hypertarget{gdd-and-transformation-dependence}{%
\subsection{3. GDD and Transformation
Dependence}\label{gdd-and-transformation-dependence}}

This section first summarizes the parts of GDD that the paper uses. It
then introduces the Box--Cox family, shows why its invariance to units
suits proportional effects, and shows when the sign of the treatment
effect is common to the Box--Cox transformations from the log to the
level.

\hypertarget{gdd-in-brief}{%
\subsubsection{3.1 GDD in brief}\label{gdd-in-brief}}

The benchmark design has three groups and three periods,
\(g,t \in \{ 0,1,2\}\). Treatment occurs only in cell \((2,2)\):
\(g = 2\) is the treated group and \(t = 2\) the post-treatment period.
Of the two untreated groups, \(g = 0\) is the base control group and
\(g = 1\) the placebo control group. Either group can take either role.
The choice works like the choice of the reference category when a
categorical variable is entered with dummy variables: switching the
roles leaves the data unchanged but changes how every interaction is
defined and estimated. We therefore call each assignment of roles a
coding of the control groups. With two untreated groups there are two
codings. Of the two pre-treatment periods, \(t = 0\) is the base period
and \(t = 1\) the far pre-period. The base period is chosen as the one
nearer treatment, since a base cell that lies closer to the treated cell
than the placebo cells do keeps the placebos informative about the
treated cell (Section 3.2 and Appendix A). Write \(\mu_{gt}\) for the
mean outcome in cell \((g,t)\) and \(\mu_{gt}(0)\) for the mean the cell
would have had without treatment. In the eight untreated cells the two
coincide, \(\mu_{gt} = \mu_{gt}(0)\). Only in the treated cell do they
differ: \(\mu_{22}\) is the observed mean with treatment,
\(\mu_{22}(0)\) the unobserved mean without it, and their difference
\(\theta = \mu_{22} - \mu_{22}(0)\) is the average treatment effect on
the treated. Every interaction is measured from the base cell \((0,0)\):

\(\gamma_{gt} = \left( \mu_{gt} - \mu_{g0} \right) - \left( \mu_{0t} - \mu_{00} \right),\quad\quad g,t \in \{ 1,2\}.\)
(3.1)

The treatment interaction \(\gamma_{22}\) equals the treatment effect
\(\theta\) plus the untreated interaction
\(\gamma_{22}(0) = \left( \mu_{22}(0) - \mu_{20} \right) - \left( \mu_{02} - \mu_{00} \right)\),
the hidden bias, which is never observed. Parallel trends sets it to
zero. Honest DiD (Rambachan and Roth, 2023) does not: it allows the
hidden bias to be nonzero within stated limits and still identifies the
sign of the treatment effect. GDD (Ryu, 2026a) extends this approach.
The other three interactions are placebos: the corner placebo
\(\gamma_{11}\), the group placebo \(\gamma_{12}\) and the time placebo
\(\gamma_{21}\). With two periods the design reduces to 3-by-2 and has
only a group placebo; with two groups it reduces to 2-by-3 and has only
a time placebo. The interactions can also be obtained from a regression:
regress the outcome on an intercept, dummies for the two non-base
groups, dummies for the two non-base periods, and the four products of a
group dummy with a period dummy; we call this the long regression. The
coefficient on the product for group \(g\) and period \(t\) equals
\(\gamma_{gt}\).

Write \(P\) for the largest placebo in absolute value. GDD bounds the
hidden bias by a multiple of it.

\textbf{Assumption MP.} \emph{For a multiple} \(M_{0} \geq 0\),
\(\left| \gamma_{22}(0) \right| \leq M_{0}P\).

Assumption MP measures every failure of parallel trends by one
yardstick, the largest placebo, whatever its source. It is stated under
the transformation used; Section 4 requires it only under some member of
a set fixed in advance.

Under Assumption MP the treatment effect lies in
\(\left\lbrack \gamma_{22} - M_{0}P,\gamma_{22} + M_{0}P \right\rbrack\),
and its sign is identified if and only if \(M_{0} < M_{B}\), where

\(M_{B} = \frac{\left| \gamma_{22} \right|}{P}.\) (3.2)

If
\(\left| \gamma_{22}(0) \right| \leq M_{0}P < \left| \gamma_{22} \right|\),
then \(\theta = \gamma_{22} - \gamma_{22}(0)\) inherits the sign of
\(\gamma_{22}\). The two inequalities play different roles. The first
involves the hidden bias, which the data cannot identify; Assumption MP
bounds it from above. In the second, \(\gamma_{22}\) and \(P\) can be
estimated from the data, but \(M_{0}\) rests on the analyst's judgment.
Rewritten as \(M_{0} < \left| \gamma_{22} \right|/P = M_{B}\), it
compares a constant set by judgment with a quantity that must be
estimated and so carries sampling error. Whether it holds can therefore
be stated only with a given confidence, through a lower confidence bound
for \(M_{B}\).

The multiplier is estimated by
\({\widehat{M}}_{B} = \left| {\widehat{\gamma}}_{22} \right|/\widehat{P}\),
with the interactions replaced by their estimates from the long
regression and \(\widehat{P}\) the largest estimated placebo in absolute
value. GDD also reports a one-sided lower confidence bound
\({\widehat{M}}_{B}^{L}\) with
\(\Pr\{ M_{B} \geq {\widehat{M}}_{B}^{L}\} \geq 1 - \xi\) in large
samples. The bound is obtained by inverting six one-sided \(t\)-tests,
one for each placebo in each direction; by the intersection--union
principle (Berger, 1982) no adjustment is needed. Both
\({\widehat{M}}_{B}\) and \({\widehat{M}}_{B}^{L}\) are estimates
computed from the data, whereas \(M_{0}\) rests on the analyst's
judgment. The data support the sign with confidence \(1 - \xi\) when
\(M_{0}\) lies below the bound, \(M_{0} < {\widehat{M}}_{B}^{L}\). If
the treatment interaction is not significant with the claimed sign, the
bound \({\widehat{M}}_{B}^{L}\) is zero. No multiple \(M_{0} \geq 0\)
then lies below it, and the data do not support the sign under any
assumption on the hidden bias. Where the context makes clear that a
sample statement is meant, we say for short that the sign is identified
with the stated confidence. When the base control group is not obvious,
both codings are estimated and the smaller bound is reported, the
adverse reading. Robustness to the transformation and robustness to the
coding are separate questions: a sign claim can survive every
transformation under one coding and fail under the other, as Section 6.2
illustrates for Card and Krueger (1994).

Since many terms appear in this paper, we fix them here. An interaction
\(\gamma_{gt}\) is the coefficient of cell \((g,t)\) in the long
regression, the difference-in-differences of that cell's mean outcome
against the base row and the base column, which meet at the base cell. A
placebo is the interaction in a cell where no treatment is present,
\(\gamma_{11}\), \(\gamma_{12}\) or \(\gamma_{21}\), and the largest
placebo \(P\) is the largest of them in absolute value. The treatment
interaction \(\gamma_{22}\) is the interaction in the treated cell; it
is the treatment effect plus the hidden bias \(\gamma_{22}(0)\), the
interaction the treated cell would show without treatment, which is
never observed. Interactions keep their signs when they are added. When
one is compared in size with a multiple of the largest placebo, its
absolute value is meant. The failure of parallel trends is what the
placebos and the hidden bias show. Three ratios to the largest placebo
are distinguished. The multiplier
\(M_{B} = \left| \gamma_{22} \right|/P\) is a population quantity; the
bound is its estimated lower confidence bound. The hidden-bias ratio
\(r = \left| \gamma_{22}(0) \right|/P\) is never observed. The two
ratios share the denominator but differ in the numerator: \(r\) has the
hidden bias alone, whereas \(M_{B}\) has the treatment interaction,
which is the sum of the hidden bias and the treatment effect. The
assumed multiple \(M_{0}\) is the value the analyst judges to be an
upper limit on the hidden-bias ratio. Under a set of transformations
(Section 4) it is an upper limit on the smallest hidden-bias ratio over
the set, the ratio at the anchor. It remains a judgment: the smallest
ratio itself is never observed. The sign is identified whenever
\(r \leq M_{0} < M_{B}\). From here on, bound and bound profile always
mean the estimated lower confidence bound and its profile over the
transformations.

\hypertarget{transformations-and-the-sign-of-the-effect}{%
\subsubsection{3.2 Transformations and the sign of the
effect}\label{transformations-and-the-sign-of-the-effect}}

The transformations considered form the Box--Cox family (Box and Cox,
1964). For a positive outcome \(y\) and a parameter
\(\lambda \in \lbrack 0,1\rbrack\), let

\(y^{(\lambda)} = \frac{y^{\lambda} - 1}{\lambda}\quad(\lambda \neq 0),\quad\quad y^{(0)} = \log y.\)
(3.3)

We also write \(h_{\lambda}(y)\) for \(y^{(\lambda)}\). The value
\(\lambda = 1\) gives the level, up to a shift, \(\lambda = 0.5\) the
square root, up to a shift and a factor, and \(\lambda = 0\) the log.
The log requires a positive outcome. With zeros, one can drop the units
with zeros, which keeps one common sample across transformations, or
restrict the set of transformations to \(\lambda > 0\). Throughout, the
family is restricted to \(\lambda \in \lbrack 0,1\rbrack\), from the log
to the level, which covers most transformations used in practice.

We write \(M_{B}(\lambda)\) for the multiplier when the outcome is
\(y^{(\lambda)}\), \({\widehat{M}}_{B}(\lambda)\) for its estimate and
\({\widehat{M}}_{B}^{L}(\lambda)\) for its estimated lower confidence
bound. The curve \(\lambda \mapsto {\widehat{M}}_{B}(\lambda)\) is the
multiplier profile, and the curve
\(\lambda \mapsto {\widehat{M}}_{B}^{L}(\lambda)\) the bound profile. In
what follows, \(\lambda\) denotes a generic member of the family, and
\(\lambda_{0}\) the anchor, a member of the set \(\Lambda\) introduced
below that need not be known.

A property that matters throughout is invariance to the units of the
outcome. The Box--Cox family is in effect the only family of
transformations under which a change in the units of the outcome leaves
a proportional treatment effect unchanged. A change of units,
\(y \mapsto cy\) with \(c > 0\), changes every member of the family only
by a factor and a shift, to
\(c^{\lambda}y^{(\lambda)} + \left( c^{\lambda} - 1 \right)/\lambda\).
Under the log, \(\lambda = 0\), the factor is one and the change is a
pure shift, \(\log c\). This multiplies every interaction and every
standard error by \(c^{\lambda}\), so the multiplier and its bound do
not depend on the units in which the outcome is recorded: the shift
cancels in every interaction, the factor cancels in the multiplier, and
each of the six \(t\)-statistics of the bound is unchanged. A shift of the outcome, \(y \mapsto y + d\), behaves differently: it changes \(h_{\lambda}\) by a factor and a shift only at \(\lambda = 1\); for \(\lambda < 1\) it bends the transformation. Only a change of units, not a shift of the origin, is harmless across the whole family. A normalized form of the family serves the display of the estimates. With \(\dot{y}\) the geometric mean of the outcome on a sample fixed in advance, \(z_{\lambda} = (y^{\lambda} - 1)/(\lambda\,\dot{y}^{\lambda - 1})\) has the units of \(y\) for every \(\lambda\), and at \(\lambda = 0\) it is \(\dot{y}\log y\). The treatment interaction is then measured in the units of the outcome along the whole family, and dividing its value at \(\lambda = 0\) by \(\dot{y}\) returns log points. Since \(z_{\lambda} = h_{\lambda}/\dot{y}^{\lambda-1}\) is \(h_{\lambda}\) multiplied by a positive constant, with no shift, every interaction and its standard error are multiplied by the same constant \(\dot{y}^{1-\lambda}\). The constant cancels in every ratio and every \(t\)-statistic, so \(M_{B}\), \(M_{H}\), their lower bounds and the profile over \(\lambda\) are unchanged. This
invariance is a requirement, not a convenience, for two reasons. First,
a statement about the treatment effect, about its sign or about a
minimum proportional size, makes sense only if it holds whatever the
units, dollars or cents, packs or cartons. Second, every tool of this
paper relies on it: the multiplier and its bound are ratios that must
not move with the units, and the smallest bound compares these ratios
across transformations. Lemma 1 states the uniqueness claimed above.

\textbf{Lemma 1.} \emph{Among differentiable increasing transformations}
\(h\) \emph{of a positive outcome, those on which every change of units
acts as a factor and a shift,} \(h(cy) = a(c)h(y) + b(c)\) \emph{for
all} \(c,y > 0\)\emph{, are exactly the positive multiples of members of
the Box--Cox family, extended to every real} \(\lambda\)\emph{, plus a
constant.}

\emph{Proof.} Differentiating in \(y\) removes the shift \(b(c)\):
\(c\,h'(cy) = a(c)\,h'(y)\). Setting \(y = 1\) gives
\(a(c) = c\,h'(c)/h'(1)\), and substituting back,
\(h'(cy)\,h'(1) = h'(c)\,h'(y)\). In words, the slope of \(h\), measured
relative to its slope at 1, is multiplicative: its value at \(cy\) is
the product of its values at \(c\) and at \(y\). The only continuous
positive functions with this property are powers (Aczél, 1966), so
\(h'(y) = h'(1)\,y^{\lambda - 1}\) for some \(\lambda\). Integrating
from 1, \(h(y) = h(1) + h'(1)\,(y^{\lambda} - 1)/\lambda\) for
\(\lambda \neq 0\) and \(h(y) = h(1) + h'(1)\log y\) for
\(\lambda = 0\): a positive multiple of a member of the Box--Cox family,
plus a constant. \(▫\)

Neither the factor nor the constant matters here, since every
interaction is a difference, which removes the constant, and every
multiplier is a ratio, which removes the factor. The \(-1/\lambda\) in
the Box--Cox form removes the part of \(y^{\lambda}/\lambda\) that
diverges as \(\lambda \to 0\), so that the family is continuous in
\(\lambda\) with the log as its member at \(\lambda = 0\). For the
purpose in this paper, the Box--Cox family is in effect the only choice:
under every member, a proportional effect keeps its meaning regardless
of the measurement units.

Transformations defined at zero by a shift, such as \(\log(1 + y)\),
lack it and are not recommended: a change of units changes them by more
than a shift and a factor, so the bound would depend on the units, which
defeats the purpose of a unit-free multiplier. Chen and Roth (2024) show
the same problem for the treatment effect itself. When treatment moves
some units between zero and positive values, the average effect measured
on such a transformation changes with the units of the outcome, for
example dollars versus cents, and can be made almost any size by
rescaling. Intuitively, a rise from 1 to 2 is a doubling in any units,
but a rise from 0 to 1 is a rise from nothing to one unit, and one unit
may be a dollar or a cent; an average that mixes the two kinds of change
takes different values as the units change. More generally, they show
that when the outcome is zero for some units and takes a range of
positive values for others, and treatment can move units between zero
and positive values, no treatment-effect parameter can be at once an
average of individual-level effects, invariant to the units, and point
identified: a kind of impossible trinity.

Each GDD analysis uses one transformation. Here the analysis is simply
repeated without fixing a transformation: the long regression is run on
\(y^{(\lambda)}\) for each \(\lambda\) in a set \(\Lambda\), eleven
times for the default set \(\{ 0,0.1,\ldots,0.9,1\}\), giving eleven
bounds. What carries across these analyses, and what does not, is best
separated at the outset. The sign of the treatment effect carries
across, under a condition on the two potential-outcome distributions in
the treated cell. Parallel trends does not: mean changes that look alike
under one transformation need not look alike under another. A less
favorable transformation creates spurious interactions across the
design. These also appear in the placebo cells, where GDD measures them.
How fully the placebos register them depends on relative distance: when
the treated group lies closer to the base control group than the placebo
control group does, or the post-treatment period closer to the base
period than the far pre-period does, the largest placebo registers at
least as much as the treated cell suffers; when the treated cell lies
relatively farther, the placebos register less (Appendix A). The
interactions, the multiplier and its bound all change with \(\lambda\).
This paper therefore states its assumption on parallel trends under a
most favorable transformation within \(\Lambda\), without specifying
which.

For the potential outcomes \(Y(1)\) and \(Y(0)\), with and without
treatment, measured in the units in which the outcome \(y\) is recorded,
we write \(Y^{(\lambda)}(1)\) and \(Y^{(\lambda)}(0)\) for their
transforms by (3.3). Stochastic dominance below compares the
distributions of \(Y(1)\) and \(Y(0)\) themselves, not those of their
transforms.

Let
\(\theta(\lambda) = E\left\lbrack Y^{(\lambda)}(1) - Y^{(\lambda)}(0) \mid g = 2,\ t = 2 \right\rbrack\)
be the average treatment effect on the treated under the Box--Cox
transformation \(\lambda \in \lbrack 0,1\rbrack\).

\textbf{Assumption SC (single crossing).} \emph{In the treated
post-treatment cell,} \(Y(1)\) \emph{and} \(Y(0)\) \emph{take values in
a bounded interval} \(\lbrack c,C\rbrack\) \emph{with} \(c > 0\)\emph{;
their distribution functions} \(F_{1}\) \emph{and} \(F_{0}\) \emph{cross
at most once, that is,} \(F_{0} - F_{1}\) \emph{changes sign at most
once on} \(\lbrack c,C\rbrack\)\emph{; and} \(\theta(0)\) \emph{and}
\(\theta(1)\) \emph{have the same strict sign.}

\textbf{Proposition 1.} \emph{The sign of} \(\theta(\lambda)\) \emph{is
the same for every} \(\lambda \in \lbrack 0,1\rbrack\) \emph{if, in the
treated post-treatment cell, either (a) the distribution of} \(Y(1)\)
\emph{dominates that of} \(Y(0)\), \emph{or is dominated by it, in the
second-order sense; or (b) Assumption SC holds.}

The two conditions differ in what they give. Under (a), stochastic
dominance, the sign is the same only in a weak sense:
\(\theta(\lambda)\) may be zero under some transformations, but it never
takes the opposite sign. For example, a treatment that only compresses the outcome and keeps its mean, narrowing its spread, has \(\theta(1) = 0\) and \(\theta(\lambda) > 0\) for \(\lambda < 1\). This is not an artifact of either transformation. Each transformation answers its own question: the level asks about the mean, which the compression leaves unchanged, and the log about the geometric mean, which the compression raises. Dominance and single crossing compare the treated outcome \(Y(1)\) with the untreated outcome \(Y(0)\) within the treated cell; they are what keeps the sign of the treatment effect the same across transformations. They are separate from parallel trends, which concerns \(Y(0)\) alone, across cells. Under (b), single crossing,
the sign is strict under every transformation, because the condition
requires a strict common sign at the two ends. Under (a), therefore, the
conclusions below hold only in the weak sense.

Every member of the family is increasing and concave, and second-order
dominance orders the expectations of all such functions, which gives
(a). First-order dominance, under which treatment does not lower, or
does not raise, the share of treated outcomes above any threshold,
implies second-order dominance, so it suffices for (a). Single crossing
always includes the condition, stated in Assumption SC, that the sign be
the same at the log and the level. Part (b) relaxes dominance in another
direction. A policy that raises low outcomes and lowers high ones, for
example, makes the two distributions cross once, and dominance then
fails. The intuition is simple. Integration by parts writes the effect
under each transformation as a weighted sum of the gaps between the two
distribution functions,
\(\theta(\lambda) = \int y^{\lambda - 1}\left\{ F_{0}(y) - F_{1}(y) \right\}\, dy\).
As \(\lambda\) rises from the log to the level, the weight
\(y^{\lambda - 1}\) shifts steadily from low outcomes to high ones. When
the distributions cross once, the gaps have one sign below the crossing
point and the other sign above it, so as the weight shifts, the weighted
sum can change sign at most once, and only in one direction. If the sign
is the same at the two ends, it cannot change at all in between.
Formally, the weight \(y^{\lambda - 1}\) is totally positive of order
two (TP\(_{2}\)): for \(\lambda' > \lambda\) the ratio
\(y^{\lambda' - \lambda}\) increases in \(y\), so raising \(\lambda\)
shifts weight toward higher outcomes and never back. By the variation
diminishing property of such kernels (Karlin, 1968), \(\theta(\lambda)\)
then changes sign in \(\lambda\) no more often than \(F_{0} - F_{1}\)
does in \(y\). First-order dominance is the case of no crossing, in
which the condition on the two ends holds automatically, in the weak
sense: the effect may be zero at an end, but it never has the opposite
sign.\footnote{Appendix C gives a direct proof for one crossing. These
  notions are familiar in economics under other names. A positive
  function is TP\(_{2}\) exactly when it is log-supermodular, that is,
  when its logarithm has increasing differences; here
  \(\partial^{2}\log y^{\lambda - 1}/\partial\lambda\,\partial y = 1/y > 0\).
  A parameterized density that is TP\(_{2}\) has the monotone likelihood
  ratio property of Karlin and Rubin (1956). The result used here, that
  a function with the single crossing property keeps it when integrated
  against a log-supermodular weight, is the tool Athey (2002) uses for
  monotone comparative statics, building on Milgrom and Shannon (1994).
  If the direction of the crossing is known, the claimed sign is needed
  at one end only: for a positive claimed sign, at the log when
  treatment spreads the outcome (\(F_{0} - F_{1}\) negative, then
  positive) and at the level when it compresses it, with the roles
  reversed for a negative sign, since Proposition 2 identifies the sign
  at the anchor and single crossing carries it to one side. A positive
  effect is compatible with both a spread and a compression, so without
  such knowledge Assumption SC requires the claimed sign at both ends.}

Single crossing can be weakened. Instead of the gap
\(G = F_{0} - F_{1}\) itself, it suffices that its running total from
the bottom, \(D(y) = \int_{c}^{y}\{F_{0}(s) - F_{1}(s)\}\,ds\), change
sign at most once. The representation used in the proof of part (a)
(Appendix C) gives a weaker version of part (b). There
\(\theta(\lambda) = h_{\lambda}'(C)D(C) + \int_{c}^{C}(1 - \lambda)y^{\lambda - 2}D(y)\, dy\)
integrates \(D\) against a positive weight, with density
\((1 - \lambda)y^{\lambda - 2}\) on \(\lbrack c,C)\) and, in addition, a
weight \(C^{\lambda - 1}\) placed at the single point \(C\). This
weight, too, shifts toward higher outcomes as \(\lambda\) rises: for
\(y' > y\) the density ratio \((y'/y)^{\lambda - 2}\) increases in
\(\lambda\), and so does the ratio of the weight placed at \(C\) to the
density at any \(y < C\). The argument of part (b) in Appendix C
therefore applies with \(D\) in place of \(G\), for \(\lambda < 1\) and
by continuity at \(\lambda = 1\): if \(D\) changes sign at most once and
\(\theta(0)\) and \(\theta(1)\) have the same strict sign, then
\(\theta(\lambda)\) has that sign for every
\(\lambda \in \lbrack 0,1\rbrack\). The condition is weaker than
Assumption SC. Since \(D(c) = 0\) and \(D' = G\), a single crossing of
\(G\) makes \(D\) move first one way and then the other, so \(D\)
changes sign at most once; but \(D\) can keep one sign while \(G\)
crosses twice, which is second-order dominance. A condition on \(D\)
thus covers both parts of Proposition 1: no sign change of \(D\) is part
(a), and one sign change with a common sign at the two ends extends part
(b). Assumption SC is kept as the main condition because it is easier to
read: treatment spreads or compresses the outcome.

It follows from Proposition 1 that if the sign is identified under any
one transformation, the same sign holds under every transformation from
the log to the level, not only under that one. However, whether the data
support the sign can differ between transformations, because the
condition \(M_{0} < {\widehat{M}}_{B}^{L}(\lambda)\) depends on
\(\lambda\).

Every interaction moves with \(\lambda\), but not in proportion: the
treatment interaction may grow relative to the largest placebo under one
transformation and shrink relative to it under another, and the standard
errors also change with the transformation. The multiplier profile
responds only to the first change, while the bound profile responds to
both. The two profiles therefore need not have their lowest points at
the same \(\lambda\): the transformation at which the bound is smallest
need not be the one at which the multiplier itself is smallest. Where
these lowest points fall does not matter for the argument: it uses only
the smallest bound over the set, compared with \(M_{0}\), and the anchor
need be neither of the two.

\hypertarget{identifying-the-sign-under-an-unknown-transformation}{%
\subsection{4. Identifying the Sign under an Unknown
Transformation}\label{identifying-the-sign-under-an-unknown-transformation}}

The researcher fixes, before estimation, the sign \(s\) (\(s = + 1\) or
\(- 1\)) claimed for the effect, and the set \(\Lambda\) of
transformations considered, by default the eleven values from the log to
the level. No fixed transformation within \(\Lambda\) needs to be
chosen. Write \(\gamma_{22}(0;\lambda)\) for the hidden bias and
\(P(\lambda)\) for the largest placebo when the outcome \(y\) is
transformed to \(y^{(\lambda)}\). The hidden-bias ratio
\(r(\lambda) = \left| \gamma_{22}(0;\lambda) \right|/P(\lambda)\) then
measures the hidden bias under \(\lambda\) as a multiple of the largest
placebo; it is never observed.

When the largest placebo is zero, the yardstick vanishes. The placebos
say nothing about the size of the hidden bias, and then Assumption MP
amounts to assuming exact parallel trends in the treated cell. If the
treatment interaction is nonzero, we set \(M_{B}(\lambda) = \infty\).
This is only a convention. It does not mean that the sign survives any
hidden bias; it only makes the condition
\(M_{B}(\lambda) \geq {\widehat{M}}_{B}^{L}(\lambda)\) hold
automatically. The case arises only conceptually: estimated placebos are
never exactly zero.

We call a member of \(\Lambda\) at which \(r(\lambda)\) attains its
minimum the anchor, or the most favorable transformation, and write
\(\lambda_{0}\) for it; if several members attain the minimum, any of
them will do. Another member is less favorable if its \(r(\lambda)\) is
larger.

\textbf{Assumption MP(}\(\lambda_{0}\)\textbf{).} \emph{For a multiple}
\(M_{0} \geq 0\),
\(r(\lambda_{0}) = \min_{\lambda \in \Lambda}r(\lambda) \leq M_{0}\).

Assumption MP(\(\lambda_{0}\)) says that the hidden bias under the
anchor is at most \(M_{0}\) times the largest placebo there. The anchor
is a population notion that serves only for the theoretical argument
below: it need not be used, or even known. What the analyst must choose
is \(M_{0}\), as small as she finds plausible for the most favorable
member of \(\Lambda\), whichever it is. The realistic case is
\(M_{0} > 0\), in which the treated cell, like the placebo cells, may
depart from parallel trends.

The argument rests on the anchor alone. The anchor is fixed by the
population, not chosen from the data, so its bound covers its multiplier
with probability at least \(1 - \xi\). The smallest bound cannot exceed
the bound at the anchor, so with the same probability it lies below
\(M_{B}(\lambda_{0})\), whichever member the anchor is. If the smallest
bound exceeds \(M_{0}\), then so does \(M_{B}(\lambda_{0})\), and the
sign is identified under the anchor and, by Proposition 1, under every
transformation.

\textbf{Proposition 2.} \emph{Suppose that (i) for every}
\(\lambda \in \Lambda\)\emph{, the bound satisfies}
\(\Pr\{ M_{B}(\lambda) \geq {\widehat{M}}_{B}^{L}(\lambda)\} \geq 1 - \xi\)
\emph{in large samples; (ii) condition (a) or (b) of Proposition 1
holds; and (iii) Assumption MP(}\(\lambda_{0}\)\emph{) holds. If}
\(\min_{\lambda \in \Lambda}{\widehat{M}}_{B}^{L}(\lambda) > M_{0}\)\emph{,
then, with confidence at least} \(1 - \xi\)\emph{, the treatment effect
has the claimed sign under every Box--Cox transformation.}

Proposition 2 rests on three conditions. Condition (i) is a property of
the bound. Condition (ii) makes the sign common across transformations;
it holds in either of two cases, second-order stochastic dominance,
which is condition (a) of Proposition 1, or single crossing, which is
condition (b), Assumption SC. Condition (iii) bounds the hidden bias at
the anchor. That the smallest bound exceeds \(M_{0}\) is not a condition
but the rule for making a claim: it is checked in the data. Each bound
needs only its own coverage, so no adjustment for multiple comparisons
is needed. This is the intersection--union principle (Berger, 1982). The
smallest bound also has a property that Proposition 2 does not need:
with probability at least \(1 - \xi\) it lies below the multiplier at
every member of \(\Lambda\) at once, since it lies below the multiplier
at the member where the multiplier is smallest. It is thus a
simultaneous lower bound for the whole multiplier profile. Appendix C
gives the proof. In outline, it runs in four steps. First, the anchor \(\lambda_{0}\) is fixed by the population, so by (i) its bound lies below \(M_{B}(\lambda_{0})\) with probability at least \(1 - \xi\); only this one bound is used, so no adjustment over \(\Lambda\) is needed. Second, the smallest bound over \(\Lambda\) is at most the bound at the anchor, so on the same event it too lies below \(M_{B}(\lambda_{0})\). Third, if the smallest bound exceeds \(M_{0}\), then \(M_{B}(\lambda_{0}) > M_{0} \geq r(\lambda_{0})\) by (iii): the hidden bias at the anchor is too small to reverse the sign of the treatment interaction there, and the sign is identified under the anchor. Fourth, by (ii) and Proposition 1, that sign holds under every Box--Cox transformation.

When \(M_{0} = 0\), Assumption MP(\(\lambda_{0}\)) says that parallel
trends holds exactly under the anchor. Parallel trends is thus assumed
not under every transformation but only under the anchor, which is
unknown. The condition of Proposition 2 is then simply that the smallest
bound be positive. Under a given transformation the bound is positive
exactly when the treatment interaction is significant with the claimed
sign, the usual requirement of a difference-in-differences analysis. The
change is that the usual test must pass under every transformation in
\(\Lambda\), not only under one: to identify the sign whatever the
transformation, its significance must be confirmed under all of them.

How does this compare with an analysis at a single fixed transformation?
The assumption is weaker: if Assumption MP holds with \(M_{0}\) at a
fixed member of \(\Lambda\), Assumption MP(\(\lambda_{0}\)) holds, but
not conversely. The weaker assumption comes at two prices. First, the
requirement on the data is stronger: if the smallest bound exceeds
\(M_{0}\), so does the bound at any fixed transformation in \(\Lambda\),
but not conversely, so the bar, though lower, must be cleared by the
smallest bound. Second, the sign must be common across transformations,
an additional condition that Proposition 1 secures under stochastic
dominance, or under single crossing with a common sign at the log and
the level. Honest DiD (Rambachan and Roth, 2023) and GDD at a fixed
transformation share the structure of the fixed-transformation side.
Table 1 sets out the differences. In short, the bar is lower and the test is harder: Assumption MP is needed only at the anchor, a single transformation that is fixed though unknown, while the data must clear the bar under every member of \(\Lambda\).

\needspace{18\baselineskip}

Table 1. Sign identification at one fixed transformation vs.~under an
unknown transformation

\begin{longtable}[]{@{}
  >{\raggedright\arraybackslash}p{(\columnwidth - 4\tabcolsep) * \real{0.1780}}
  >{\raggedright\arraybackslash}p{(\columnwidth - 4\tabcolsep) * \real{0.3403}}
  >{\raggedright\arraybackslash}p{(\columnwidth - 4\tabcolsep) * \real{0.4712}}@{}}
\toprule\noalign{}
\begin{minipage}[b]{\linewidth}\raggedright
\end{minipage} & \begin{minipage}[b]{\linewidth}\raggedright
One fixed transformation
\end{minipage} & \begin{minipage}[b]{\linewidth}\raggedright
Unknown transformation (this paper)
\end{minipage} \\
\midrule\noalign{}
\endhead
\bottomrule\noalign{}
\endlastfoot
Where \(M_{0}\) bounds the hidden bias & At the transformation used & At
the anchor, the most favorable member of \(\Lambda\), which need not be
known \\
Evidence required & The bound at that transformation & The smallest
bound over \(\Lambda\) \\
What is identified & The sign, and the size of the effect under that
transformation & The sign under every transformation, and a minimum
proportional effect \\
Additional assumption & None & Sign common across transformations \\
\end{longtable}

\emph{Note:} The column for one fixed transformation covers Honest DiD
(Rambachan and Roth, 2023) and GDD at a fixed \(\lambda\).

The approach has both advantages and costs. Since the transformation
need not be chosen, the issue of choosing it from the data does not
arise. The multiple need only be plausible at one member of \(\Lambda\),
the anchor, whichever it is. An analyst who has fixed a transformation
under which parallel trends fails badly must defend a large multiple;
here a small multiple under the anchor, the most favorable
transformation, suffices, and she need not even know which one that is.
On the cost side, the approach identifies only the sign of the treatment
effect, not its size under a given transformation. This limit can be
overcome: dividing the treated group's post-treatment outcomes by the
factor that expresses a minimum proportional effect fixed in advance
turns that effect into a question about the sign. The approach also
relies on an additional assumption, a sign common across
transformations, which the data cannot fully check. And the smallest
bound can be much lower than the bound under the anchor, which is the
price of not knowing the anchor.

\hypertarget{identifying-a-minimum-proportional-effect}{%
\subsection{5. Identifying a Minimum Proportional
Effect}\label{identifying-a-minimum-proportional-effect}}

That a treatment effect exists is often not enough. A treatment incurs
costs: budgets, administrative and physical resources, and the time and
effort of those affected. A program that lowers consumption, or raises
employment, by a small fraction of a percent may not be worth these
costs, and the decision to adopt, extend or repeal it turns on whether
the effect exceeds a minimum threshold, not merely zero. Regulators and
clinicians work the same way, fixing in advance a smallest effect that
would matter. The distinction is that between statistical and economic
significance (McCloskey and Ziliak, 1996): the sign says that the
treatment works at all; a minimum effect says that it works enough to
matter. A proportional threshold is natural here. Benefits usually scale
with the level of the outcome, policy is debated in percentages, and, as
shown below, only a proportional change carries the same meaning under
every transformation in the Box--Cox family. Like the claimed sign, the
threshold comes from outside the data, from costs, benefits or policy
goals, and is fixed before the data are seen.

The same argument in this paper identifies more than the sign. Fix in
advance a proportional change, say a rise of 5 percent, and set
\(d = 1.05\). Dividing only the treated cell's observed outcomes, those
of the treated group after treatment, by \(d\) turns the question
whether the effect is at least that large into one about the sign. For
every Box--Cox transformation and positive \(y\) and \(y\prime\),
\(h_{\lambda}(y/d) - h_{\lambda}(y\prime) = d^{- \lambda}\left\lbrack h_{\lambda}(y) - h_{\lambda}(dy\prime) \right\rbrack\),
so the effect on the rescaled outcome is positive exactly when
\(E\left\lbrack h_{\lambda}\left( Y(1) \right) \right\rbrack > E\left\lbrack h_{\lambda}\left( dY(0) \right) \right\rbrack\),
that is, when the effect is at least a 5 percent rise in the terms of
transformation \(\lambda\).

The rescaling touches only the outcome of the treated cell; for a rise,
with \(d > 1\), it lowers that outcome, and for a fall it raises it. The
placebos, the hidden bias and Assumption MP(\(\lambda_{0}\)) concern
untreated outcomes and are unchanged, so GDD, the bound profile and
Proposition 2 apply as they stand. The only condition that changes is
that of Proposition 1, which must now hold between \(Y(1)/d\) and
\(Y(0)\). Under stochastic dominance, for a minimum rise of 5 percent,
\(Y(1)\) must dominate \(dY(0)\) in the second-order sense, a condition
that grows stronger as \(d\) moves away from 1.

The idea of rescaling treated outcomes, so that a hypothesis about the
size of an effect becomes one of no effect, is not new. In randomization
inference, dividing treated responses by \(\delta\) turns the hypothesis
that treatment multiplies every unit's response by \(\delta\) into the
null hypothesis of no effect (Rosenbaum, 2010, Section 2.4.5). The use
here differs in two respects. First, the effect is still proportional,
but only on average, not unit by unit. What is identified is the average
treatment effect on the treated. Units may differ in their effects.
Second, this holds whichever member of the Box--Cox family is
appropriate, because a proportional threshold is preserved by every
Box--Cox transformation.

\textbf{Proposition 3.} \emph{Fix} \(d > 0\) \emph{in advance, and apply
GDD after dividing the treated group's post-treatment outcomes by}
\(d\), \emph{with the claimed sign positive if} \(d > 1\) \emph{and
negative if} \(d < 1\). \emph{Suppose that, in the treated
post-treatment cell, condition (a) or (b) of Proposition 1 holds with}
\(Y(1)/d\) \emph{in place of} \(Y(1)\), \emph{that Assumption
MP(}\(\lambda_{0}\)\emph{) holds, and that for every}
\(\lambda \in \Lambda\) \emph{the bound satisfies}
\(\Pr\{ M_{B}(\lambda) \geq {\widehat{M}}_{B}^{L}(\lambda)\} \geq 1 - \xi\)
\emph{in large samples. If the smallest bound over} \(\Lambda\)
\emph{exceeds} \(M_{0}\), \emph{then, with confidence at least}
\(1 - \xi\),
\(E\left\lbrack h_{\lambda}\left( Y(1) \right) \right\rbrack - E\left\lbrack h_{\lambda}\left( dY(0) \right) \right\rbrack\)
\emph{has the claimed sign under every Box--Cox transformation; that is,
under every Box--Cox transformation the effect is at least the
proportional change fixed by} \(d\), \emph{a rise of at least} \(d - 1\)
\emph{if} \(d > 1\) \emph{and a fall of at least} \(1 - d\) \emph{if}
\(d < 1\).

In terms of means, the conclusion of Proposition 3 under \(h_{\lambda}\)
reads
\(E\lbrack Y(1)^{\lambda}\rbrack \geq d^{\lambda}E\lbrack Y(0)^{\lambda}\rbrack\)
for a rise, with the inequality reversed for a fall, and
\(E\lbrack\log Y(1)\rbrack - E\lbrack\log Y(0)\rbrack \geq \log d\) at
\(\lambda = 0\). The power mean of order \(\lambda\),
\((E\lbrack Y^{\lambda}\rbrack)^{1/\lambda}\), of the treated outcome is
thus at least \(d\) times that of the untreated outcome for a rise, and
at most \(d\) times it for a fall. The geometric mean is the case
\(\lambda = 0\) and the arithmetic mean the case \(\lambda = 1\). A
minimum proportional effect supported under every Box--Cox
transformation therefore holds at once for all these means.

Whether the claimed effect is a rise or a fall, the minimum effect must
be stated in proportional terms. The reason is the identity
\(h_{\lambda}(dy) = d^{\lambda}h_{\lambda}(y) + h_{\lambda}(d)\): the
comparison value
\(E\left\lbrack h_{\lambda}\left( dY(0) \right) \right\rbrack\) is a
known linear function of the counterfactual mean
\(E\left\lbrack h_{\lambda}\left( Y(0) \right) \right\rbrack\), which
parallel trends for the untreated outcome identifies as before. An
additive treatment effect, say of 5 units, has no such property. For
example, \(E\left\lbrack \log\left( Y(0) + 5 \right) \right\rbrack\)
depends on the whole distribution of \(Y(0)\), not only on
\(E\left\lbrack \log Y(0) \right\rbrack\).

A second requirement concerns \(d\) itself. Its value must be fixed in
advance. Trying several values and reporting the most demanding one that
passes, the largest fall or the largest rise, would make \(d\) depend on
the data, and the confidence statement would no longer hold.

Three points sum up what the proposition does. First, it turns the
identification of a minimum effect into the identification of a sign, so
everything said about the sign carries over. Second, under stochastic
dominance between \(Y(1)/d\) and \(Y(0)\), or a single crossing of their
distributions with a common sign at the log and the level, the
conclusion does not depend on the transformation used. Third, under
stochastic dominance the condition grows stronger with the minimum
effect. For a rise, with \(d > 1\), \(Y(1) \geq Y(1)/d\), so for every
increasing concave \(u\),
\(E\lbrack u\left( Y(1) \right)\rbrack \geq E\lbrack u\left( Y(1)/d \right)\rbrack \geq E\lbrack u\left( Y(0) \right)\rbrack\);
the condition for the minimum effect thus implies the condition for the
sign, and it gets stronger the farther \(d\) lies from 1. The same holds
for a fall. Under single crossing the condition applies to \(Y(1)/d\)
and \(Y(0)\), with a common sign of the rescaled effect at the log and
the level; it need not grow stronger with \(d\).

\hypertarget{simulation-and-empirical-illustrations}{%
\subsection{6. Simulation and Empirical
Illustrations}\label{simulation-and-empirical-illustrations}}

We first use simulated data, in which the true multiplier is known, to
check how often the bound wrongly exceeds it and how close it comes from
below. We then apply the bounds to California's tobacco control program,
Proposition 99 (Abadie, Diamond and Hainmueller, 2010), and to Card and
Krueger's (1994) study of New Jersey's minimum wage.

\hypertarget{monte-carlo-evidence}{%
\subsubsection{6.1 Monte Carlo evidence}\label{monte-carlo-evidence}}

A desirable lower bound should satisfy two properties, coverage and
informativeness. It should lie below the true multiplier: a 95\% bound
should exceed the true multiplier in no more than 5\% of the
replications. Among bounds that stay below, one that comes closer is
more informative. Tables 2 and 3 report the first property as coverage,
the share of Monte Carlo samples in which the bound lies below the true
multiplier, and the second as the median of the bound over the Monte
Carlo samples. They also report, for assumed multiples \(M_{0} = 0\) and
2, how often a sign claim is made, that is, how often the smallest bound
exceeds \(M_{0}\).

We simulate 3-by-3 designs in which the true multiplier profile is known
(Appendix B). Each design has 400 units per cell and is run at two
levels of precision, with 2,000 replications. In Design L the outcome is
lognormal and is generated additively in logs; in Design G it is
gamma-distributed and is generated additively in levels. The placebo
cells carry small fixed interactions under that transformation, so parallel trends
holds only approximately, and the treatment interaction is the treatment
effect plus a hidden bias. This is the general case, and Table 2 reports
it. The bounds, and hence the claims, depend only on the treatment
interaction and the placebos, not on how the treatment interaction
splits into the treatment effect and hidden bias. Every claim is correct
whichever member of \(\Lambda\) the anchor is. The generating
transformation need not be the anchor. Table 2 does not need it. The
boundary case, in Table 3, requires no new design: it uses the same
samples and reads the whole treatment interaction as hidden bias.
Treatment then has no effect, \(\theta(\lambda) = 0\) under every
\(\lambda\). Any claim of an effect is then a Type I error, and Table 3
shows whether the probability of claiming an effect when there is none
stays within the nominal level of 5 percent, the error that Proposition
2 controls.

\needspace{18\baselineskip}

Table 2. Monte Carlo study, the general case: placebos and hidden bias
both present

\begin{longtable}[]{@{}
  >{\raggedright\arraybackslash}p{(\columnwidth - 8\tabcolsep) * \real{0.4000}}
  >{\raggedright\arraybackslash}p{(\columnwidth - 8\tabcolsep) * \real{0.1500}}
  >{\raggedright\arraybackslash}p{(\columnwidth - 8\tabcolsep) * \real{0.1500}}
  >{\raggedright\arraybackslash}p{(\columnwidth - 8\tabcolsep) * \real{0.1500}}
  >{\raggedright\arraybackslash}p{(\columnwidth - 8\tabcolsep) * \real{0.1500}}@{}}
\toprule\noalign{}
\begin{minipage}[b]{\linewidth}\raggedright
\end{minipage} & \begin{minipage}[b]{\linewidth}\raggedright
Design L, low
\end{minipage} & \begin{minipage}[b]{\linewidth}\raggedright
Design L, high
\end{minipage} & \begin{minipage}[b]{\linewidth}\raggedright
Design G, low
\end{minipage} & \begin{minipage}[b]{\linewidth}\raggedright
Design G, high
\end{minipage} \\
\midrule\noalign{}
\endhead
\bottomrule\noalign{}
\endlastfoot
True \(M_{B}\): log & 3.00 & 3.00 & 2.18 & 2.18 \\
True \(M_{B}\): level & 1.43 & 1.43 & 3.00 & 3.00 \\
Smallest true \(M_{B}\) & 1.43 & 1.43 & 2.18 & 2.18 \\
Median smallest bound & 0.31 & 1.06 & 0.49 & 1.84 \\
Pointwise coverage: log & 1.000 & 0.985 & 1.000 & 0.950 \\
Pointwise coverage: level & 0.974 & 0.959 & 1.000 & 0.978 \\
Simultaneous coverage & 0.982 & 0.959 & 1.000 & 0.986 \\
Claim rate, assumed \(M_{0} = 0\) & 0.812 / 0.977 & 1.000 / 1.000 &
0.811 / 0.813 & 1.000 / 1.000 \\
Claim rate, assumed \(M_{0} = 2\) & 0.001 / 0.015 & 0.000 / 0.671 &
0.001 / 0.004 & 0.142 / 0.636 \\
\end{longtable}

\emph{Note:} Normal bounds at \(\xi = 0.05\),
\(\Lambda = \{ 0,0.1,\ldots,0.9,1\}\); 2,000 replications in each case;
standard errors from the cell variances. ``Low'' and ``high'' precision
correspond to large and small error variances in the data generating
process (\(\sigma = 0.8\) and 0.2 in Design L; \(\alpha = 2\) and 50 in
Design G; Appendix B). The smallest bound is the minimum of the
pointwise bounds over all eleven members of \(\Lambda\); its
simultaneous coverage is the share of samples in which it lies below the
true multiplier at every member of \(\Lambda\) at once, that is, below
the smallest true multiplier. The two need not occur at the same
transformation. Pointwise coverage is shown at the two ends of
\(\Lambda\), the log and the level. Last two rows: the share of samples
in which a sign claim is made, that is, in which the smallest bound
exceeds \(M_{0}\), followed by the share in which the bound at the
generating transformation does, an infeasible benchmark; the generating
transformation is the log in Design L and the level in Design G.

At high precision the pointwise coverage is closer to the nominal 0.95;
at low precision the bounds lie far below the true multiplier, and the
coverage is closer to 1. In every case the smallest bound lies below the
true multiplier at every transformation simultaneously in at least 95
percent of the samples, as Section 4 shows.

The anchor and the transformation with the smallest multiplier need not
coincide, since \(r(\lambda)\) has the hidden bias alone in its
numerator and \(M_{B}(\lambda)\) the treatment interaction. In the
boundary case the effect is zero, so \(r(\lambda) = M_{B}(\lambda)\)
under every \(\lambda\). The anchor is where the multiplier is smallest:
the level in Design L and the log in Design G, neither of which is the
generating transformation. Under the generating transformation the placebos are
small while the hidden bias is the whole treatment interaction, so its
ratio to the largest placebo is large; under the other end of
\(\Lambda\) the interactions that the change of transformation creates
enlarge the placebos or offset the hidden bias, and the ratio is
smaller.

The last rows of Table 2 show what the weaker assumption costs.
\(M_{0}\) is the multiple the analyst assumes. The rows measure how
often a correct claim is made. With \(M_{0} = 0\) the smallest bound
exceeds \(M_{0}\) whenever the treatment interaction is significant
under every member of \(\Lambda\); this happens in every sample at high
precision and in about 80 percent at low precision. As \(M_{0}\) rises,
the share of samples in which the smallest bound exceeds \(M_{0}\)
falls. This share is also lower than the share for the bound at the
generating transformation, an infeasible benchmark. In Design L at high
precision, a multiple of 2 is never cleared by the smallest bound, since
the smallest true multiplier is 1.43, but is cleared in 67 percent of
the samples at the log. The gap is the price of not fixing a
transformation.

\needspace{18\baselineskip}

Table 3. Monte Carlo study, the boundary case: no treatment effect, the
treatment interaction is all hidden bias

\begin{longtable}[]{@{}
  >{\raggedright\arraybackslash}p{(\columnwidth - 8\tabcolsep) * \real{0.4000}}
  >{\raggedright\arraybackslash}p{(\columnwidth - 8\tabcolsep) * \real{0.1500}}
  >{\raggedright\arraybackslash}p{(\columnwidth - 8\tabcolsep) * \real{0.1500}}
  >{\raggedright\arraybackslash}p{(\columnwidth - 8\tabcolsep) * \real{0.1500}}
  >{\raggedright\arraybackslash}p{(\columnwidth - 8\tabcolsep) * \real{0.1500}}@{}}
\toprule\noalign{}
\begin{minipage}[b]{\linewidth}\raggedright
\end{minipage} & \begin{minipage}[b]{\linewidth}\raggedright
Design L, low
\end{minipage} & \begin{minipage}[b]{\linewidth}\raggedright
Design L, high
\end{minipage} & \begin{minipage}[b]{\linewidth}\raggedright
Design G, low
\end{minipage} & \begin{minipage}[b]{\linewidth}\raggedright
Design G, high
\end{minipage} \\
\midrule\noalign{}
\endhead
\bottomrule\noalign{}
\endlastfoot
Anchor & level & level & log & log \\
Hidden-bias ratio at the anchor, \(r\left( \lambda_{0} \right)\) & 1.43
& 1.43 & 2.18 & 2.18 \\
Wrong-claim rate, assumed \(M_{0} = 0\) & 0.812 & 1.000 & 0.811 &
1.000 \\
Wrong-claim rate, assumed \(M_{0} = 2\) & 0.001 & 0.000 & 0.001 &
0.142 \\
Wrong-claim rate, assumed \(M_{0} = r\left( \lambda_{0} \right)\) &
0.018 & 0.041 & 0.000 & 0.014 \\
\end{longtable}

\emph{Note:} Settings as in Table 2. The boundary case uses the samples
of Table 2, with the treatment interaction read as hidden bias;
treatment there has no effect, so every claim is wrong. With a zero
effect, \(r(\lambda) = M_{B}(\lambda)\) under every \(\lambda\), and
\(r\left( \lambda_{0} \right)\) is the smallest true multiplier in Table
2. Assumption MP(\(\lambda_{0}\)) holds when
\(M_{0} \geq r\left( \lambda_{0} \right)\): for \(M_{0} = 2\) and
\(M_{0} = r\left( \lambda_{0} \right)\) in Design L, and only for
\(M_{0} = r\left( \lambda_{0} \right)\) in Design G. At
\(M_{0} = r\left( \lambda_{0} \right)\) a claim is made exactly when the
smallest bound exceeds the smallest true multiplier, so the last row, an
infeasible benchmark, equals one minus the simultaneous coverage in
Table 2. Wrong-claim rate: the share of samples in which the smallest
bound exceeds \(M_{0}\), here the rate of Type I error.

Table 3 is the case of no effect, so every claim of an effect is a Type
I error. How often it occurs depends on the benchmark the claim must
clear, and that benchmark is \(M_{0}\), the analyst's judgment.
Assumption MP(\(\lambda_{0}\)) holds only for
\(M_{0} \geq r\left( \lambda_{0} \right)\), 1.43 in Design L and 2.18 in
Design G, and the three rows compare three judgments.

An overconfident judgment sets \(M_{0}\) below
\(r\left( \lambda_{0} \right)\). The Type I error is then not
controlled. With \(M_{0} = 0\), the usual requirement of a significant
treatment interaction, wrong claims occur in 81 to 100 percent of the
samples, and with \(M_{0} = 2\), still below 2.18 in Design G, in 14
percent at high precision. At low precision in Design G the share is
only 0.1 percent.

A judgment that is exactly right sets
\(M_{0} = r\left( \lambda_{0} \right)\), an infeasible benchmark. This
is the smallest multiple under which Assumption MP(\(\lambda_{0}\))
holds, and hence the one at which a wrong claim is most likely among
those the assumption allows. Wrong claims then occur in at most 4.1
percent of the samples, within the 5 percent that Proposition 2 allows.

A cautious judgment sets \(M_{0}\) above
\(r\left( \lambda_{0} \right)\), as \(M_{0} = 2\) does in Design L. The
Type I error is then controlled with room to spare, at most 0.1 percent.
The cost is a larger Type II error: Table 2 shows that in Design L the
same multiple clears the smallest bound in at most 0.1 percent of the
samples even when the effect is real, so power is almost lost.

\hypertarget{empirical-illustrations-proposition-99-and-new-jerseys-minimum-wage}{%
\subsubsection{6.2 Empirical illustrations: Proposition 99 and New
Jersey's minimum
wage}\label{empirical-illustrations-proposition-99-and-new-jerseys-minimum-wage}}

Table 4 summarizes the two applications. The first is the 3-by-3 rebuild
of Abadie et al.~(2010) used in Ryu (2026a, 2026b): California is
treated, and the 38 donor states are split into the seven in the West
and the 31 outside it. The second is Card and Krueger's (1994) survey of
fast-food restaurants before and after New Jersey raised its minimum
wage from \$4.25 to \$5.05 in April 1992. The Pennsylvania stores are
split into the Philadelphia suburbs (area 1) and the Easton area (area
2), so the design is 3-by-2, as in Ryu (2026b). Card and Krueger (1994)
set the second-wave employment of closed stores to zero. Here stores
with a missing or zero outcome in either wave are dropped, so that every
transformation uses the same 378 stores, and the results concern stores
that stayed open.\footnote{Of the 378 stores, 34 are in area 1, 40 in
  area 2 and 304 in New Jersey. Six further stores, not among them,
  report zero FTE in the second wave, all six having closed permanently
  by then; none reports zero in the first wave. Dropping them could
  matter. To gauge how much, the bound can be computed with them under
  the members of \(\Lambda\) defined at zero, those with
  \(\lambda > 0\); the level allows a direct comparison with Ryu
  (2026b). Under the area-1 coding the bound in levels is 0.67 with
  them, and 0.65 without.}

\needspace{18\baselineskip}

Table 4. The two applications

\begin{longtable}[]{@{}
  >{\raggedright\arraybackslash}p{(\columnwidth - 4\tabcolsep) * \real{0.2280}}
  >{\raggedright\arraybackslash}p{(\columnwidth - 4\tabcolsep) * \real{0.2176}}
  >{\raggedright\arraybackslash}p{(\columnwidth - 4\tabcolsep) * \real{0.5440}}@{}}
\toprule\noalign{}
\begin{minipage}[b]{\linewidth}\raggedright
\end{minipage} & \begin{minipage}[b]{\linewidth}\raggedright
Proposition 99
\end{minipage} & \begin{minipage}[b]{\linewidth}\raggedright
Card and Krueger (1994)
\end{minipage} \\
\midrule\noalign{}
\endhead
\bottomrule\noalign{}
\endlastfoot
Treated group & California (1) & New Jersey stores (304) \\
Control groups & West (7 states); other states (31) & Area 1,
Philadelphia suburbs (34 stores); area 2, Easton area (40 stores) \\
Periods & 1970--1979, 1980--1988, 1989--2000 & February--March 1992,
November--December 1992 \\
Design & 3-by-3 & 3-by-2, group placebo only \\
Outcome & Per-capita cigarette sales, packs & Full-time-equivalent
employment (FTE): full-time workers plus managers plus half the
part-time workers \\
Clustering & State & Store \\
\end{longtable}

\emph{Note:} The base period is 1980--1988 for Proposition 99 and the
first survey wave for Card and Krueger (1994). Both codings of the base
control group are reported in each application, and
\(\Lambda = \{ 0,0.1,\ldots,0.9,1\}\) in both.

Figure 1. Estimated multiplier and bound profiles of the two
applications

\begin{center}
\begingroup%
\makeatletter%
%
\makeatother%
\endgroup%

\end{center}

\emph{Note:} Solid lines are the estimated lower confidence bounds
\({\widehat{M}}_{B}^{L}(\lambda)\), normal bounds at \(\xi = 0.05\);
dashed lines are the estimated multipliers
\({\widehat{M}}_{B}(\lambda)\); both are plotted as functions of
\(\lambda\) under each coding of the base control group.

\needspace{18\baselineskip}

Table 5. Estimates of the multiplier and its lower bound

\begin{longtable}[]{@{}
  >{\raggedright\arraybackslash}p{(\columnwidth - 12\tabcolsep) * \real{0.4000}}
  >{\raggedright\arraybackslash}p{(\columnwidth - 12\tabcolsep) * \real{0.1000}}
  >{\raggedright\arraybackslash}p{(\columnwidth - 12\tabcolsep) * \real{0.1000}}
  >{\raggedright\arraybackslash}p{(\columnwidth - 12\tabcolsep) * \real{0.1000}}
  >{\raggedright\arraybackslash}p{(\columnwidth - 12\tabcolsep) * \real{0.1000}}
  >{\raggedright\arraybackslash}p{(\columnwidth - 12\tabcolsep) * \real{0.1000}}
  >{\raggedright\arraybackslash}p{(\columnwidth - 12\tabcolsep) * \real{0.1000}}@{}}
\toprule\noalign{}
\begin{minipage}[b]{\linewidth}\raggedright
Application, base control group
\end{minipage} & \begin{minipage}[b]{\linewidth}\raggedright
\({\widehat{M}}_{B}\): log
\end{minipage} & \begin{minipage}[b]{\linewidth}\raggedright
level
\end{minipage} & \begin{minipage}[b]{\linewidth}\raggedright
\({\widehat{M}}_{B}^{L}\): log
\end{minipage} & \begin{minipage}[b]{\linewidth}\raggedright
level
\end{minipage} & \begin{minipage}[b]{\linewidth}\raggedright
Smallest: sign
\end{minipage} & \begin{minipage}[b]{\linewidth}\raggedright
Smallest: 5\%
\end{minipage} \\
\midrule\noalign{}
\endhead
\bottomrule\noalign{}
\endlastfoot
Proposition 99, West & 2.81 & 1.61 & 1.98 & 0.71 & 0.71 & 0.54 \\
Proposition 99, non-West & 2.69 & 1.61 & 2.32 & 1.15 & 1.15 & 0.98 \\
Card and Krueger, area 1 & 1.17 & 1.36 & 0.53 & 0.65 & 0.53 & 0.01 \\
Card and Krueger, area 2 & 0.17 & 0.36 & 0 & 0 & 0 & 0 \\
\end{longtable}

\emph{Note:} Normal bounds at \(\xi = 0.05\). The multiplier and its
lower bound are estimated at all eleven values of \(\lambda\) in
\(\Lambda = \{ 0,0.1,\ldots,0.9,1\}\); the table reports the two ends,
the log and the level. Smallest: the smallest estimated lower bound over
all eleven, for the sign and for the 5\% minimum effect, a fall of at
least 5 percent in Proposition 99 (\(d = 0.95\)) and a rise of at least
5 percent in Card and Krueger (\(d = 1.05\)).

The two profiles move in opposite directions (Figure 1 and Table 5). In
Proposition 99 the bound falls as \(\lambda\) rises, under the West
coding from 1.98 in logs to 0.71 in levels. The fall comes from the
treatment interaction, which shrinks from \(- 34.34\) to \(- 18.47\),
while the binding corner placebo barely moves, from \(- 12.21\) to
\(- 11.50\); on the normalized scale\footnote{For display we use the
  normalized form
  \(y^{\lbrack\lambda\rbrack} = \left( y^{\lambda} - 1 \right)/\left( \lambda{\dot{y}}^{\lambda - 1} \right)\),
  with \(y^{\lbrack 0\rbrack} = \dot{y}\log y\), where \(\dot{y}\) is
  the geometric mean of the outcome over all observations. Its
  coefficients are then approximately in units of the outcome whatever
  \(\lambda\) is. The reason is that the derivative of
  \(y^{\lbrack\lambda\rbrack}\) with respect to \(y\) is
  \(\left( y/\dot{y} \right)^{\lambda - 1}\), which equals one at the
  geometric mean: near \(\dot{y}\), a change of one unit in \(y\)
  changes \(y^{\lbrack\lambda\rbrack}\) by about one unit, whatever
  \(\lambda\) is. A coefficient on the normalized scale thus reads
  approximately as a change in the units of the outcome, and
  interactions can be compared across transformations on a common scale.}
the treatment interaction and the placebo are both in packs near the
geometric mean. California's consumption was below that of either donor
group, so its decline is smaller in packs than in proportion. In Card
and Krueger (1994) the bound under the area-1 coding rises from 0.53 to
0.65, as the treatment interaction grows faster than the group placebo:
from 2.81 to 4.53, against 2.39 to 3.34. Under the area-2 coding the
bound is zero throughout; the treatment interaction has \(t\)-statistics
of only 0.3 to 0.6.

In Proposition 99 the smallest bound over \(\Lambda\) is 0.71 under the
West coding and 1.15 under the non-West coding, so 0.71 under the
adverse reading. By Proposition 2, the fall in sales is identified if,
under some transformation in \(\Lambda\), the hidden bias is less than
0.71 times the largest placebo under that transformation. The value 0.71
is a lower confidence bound on how large a hidden bias, relative to the
largest placebo, the sign can tolerate. With a single treated state, the
cluster-robust variance contains no trace of California's own variation,
and the bound tends to be too high (Conley and Taber, 2011; Ferman and
Pinto, 2019).\footnote{Under the Conley--Taber-type bound of Ryu
  (2026a), applied to this design in Ryu (2026b), the bound falls in
  levels to zero under the West coding and to about 0.16 under the
  non-West coding, and in logs to about 1.21 and 1.48. The smallest
  bound over \(\Lambda\) is then zero under the West coding, so the sign
  claim rests on naïve cluster-robust inference and should be read with
  this qualification.}

Section 5 also asks whether the fall was at least 5 percent, a minimum
set in advance for illustration. By Proposition 3, dividing California's
sales from 1989 on by \(d = 0.95\) turns this into a question about the
sign. The smallest bound is then 0.54 under the West coding and 0.98
under the non-West coding. The program thus reduced consumption by at
least 5 percent if, under some transformation in \(\Lambda\), the hidden
bias is less than 0.54 times the largest placebo there.

In Card and Krueger (1994) the smallest bound is 0.53 under the area-1
coding and zero under the area-2 coding. Under the area-1 coding the
rise in New Jersey employment relative to Pennsylvania is identified if,
under some transformation in \(\Lambda\), the hidden bias is less than
0.53 times the group placebo there; under the area-2 coding the data do
not support the sign even under exact parallel trends. The codings
differ because employment fell sharply in area 1, from 24.8 to 21.0
FTEs, and hardly changed in area 2, from 22.3 to 21.7, while New
Jersey's rose slightly, from 20.6 to 21.2. The profile adds that the
contrast does not depend on the transformation: under the area-1 coding
the bound is positive under every member of \(\Lambda\), and under the
area-2 coding it is zero under every member. A rise of at least 5
percent (\(d = 1.05\)) is hardly identified: the smallest bound is only
0.01 under the area-1 coding and zero under the area-2 coding. The
literature that followed Card and Krueger (1994) debated the employment
data (Neumark and Wascher, 2000; Card and Krueger, 2000). Here the data
are held fixed, and still the conclusion depends on which Pennsylvania
area is the base control group.

The two applications also differ in how well their designs guard against
a less favorable transformation. In Proposition 99 under the West
coding, California lies closer to the base control group than the
placebo control group does, so the placebos show at least the distortion
that a less favorable transformation would cause in the treated cell; an
analysis in logs alone then passes the check of Appendix A. In Card and
Krueger (1994) under the area-1 coding, New Jersey lies farther from the
base area than the placebo area does, so the placebo understates that
distortion.

\hypertarget{recommended-practice-and-conclusion}{%
\subsection{7. Recommended Practice and
Conclusion}\label{recommended-practice-and-conclusion}}

Applying GDD over transformations takes six steps. The first is to state
the design: define the groups, the periods and the base cell, and set
the claimed sign of the treatment effect. If the base control group is
not obvious, both codings are stated. The treated group should lie no
farther from the base control group than the placebo control group does.
The base period should be the pre-treatment period nearest treatment.

The second step is to fix, before estimation, the set \(\Lambda\) of
transformations under which parallel trends may hold at least
approximately; the default is the grid \(\{ 0,0.1,\ldots,0.9,1\}\) on
the family, from the log to the level. The third step checks the
outcome. With zeros, either the units with zeros are dropped and the
change is reported, or \(\Lambda\) is restricted to \(\lambda > 0\).

The fourth step computes the bound profile, the lower confidence bound
for the multiplier under every transformation in \(\Lambda\), for each
coding, and takes its smallest value. This gives the main result: if,
under some transformation in \(\Lambda\), the hidden bias is less than
the smallest bound times the largest placebo there, the sign is
identified, and when the sign is common across transformations, it is
the sign under every transformation from the log to the level. The fifth
step turns to a minimum proportional effect: it is fixed in advance, the
treated group's post-treatment outcomes are divided by the factor that
expresses it, and the fourth step is repeated. The last step is to
report. The bound profile is plotted for each coding, and the bounds at
the log and the level are given, together with the smallest bound over
\(\Lambda\), for the sign and for any minimum effect.

The sign of the treatment effect is common to all transformations from
the log to the level under stochastic dominance, or under single
crossing with a common sign at the log and the level. The sign is then
supported when the smallest lower bound over a set fixed in advance
exceeds \(M_{0}\), the multiple judged plausible for the hidden bias at
the anchor, the most favorable member of the set. Compared with an
analysis at a fixed transformation, as in Honest DiD, the bar is lower
but the test harder. The same device identifies a minimum proportional
effect fixed in advance, by dividing the treated group's post-treatment
outcomes by the factor that expresses it. The choice of transformation,
failures of parallel trends and the identification of the effect, its
sign or a minimum proportional size, are thus handled within one frame.
Proposition 99 shows the method at work: the fall in sales is supported
under every transformation and both codings, and so is a fall of at
least 5 percent, with a smallest bound of 0.54. Card and Krueger (1994)
shows the limits. The sign is supported only under the area-1 coding,
for multiples below 0.53, and not under the area-2 coding.

\hypertarget{declaration-of-generative-ai-and-ai-assisted-technologies-in-the-writing-process}{%
\subsection{Declaration of Generative AI and AI-Assisted Technologies in
the Writing
Process}\label{declaration-of-generative-ai-and-ai-assisted-technologies-in-the-writing-process}}

During the preparation of this manuscript, the author used Claude
(Anthropic), a generative AI tool, to support drafting, document
organization, computational checking, and language editing. The author
reviewed and edited the resulting material, verified the substantive
arguments, computations and cited references, and takes full
responsibility for the content of the manuscript.

\hypertarget{data-and-code-availability}{%
\subsection{Data and Code Availability}\label{data-and-code-availability}}

The Box--Cox profile, the claim rule, the minimum proportional effect and the reference multiple are implemented in the function boxcox\_profile of the open-source package gdd for Python and R, available at \url{https://github.com/Keunkwan/GDD} (version 1.0.0). The repository includes the public data and the scripts that reproduce Table 5 and Table A.1.

\hypertarget{appendix-a.-using-one-fixed-transformation}{%
\subsection{Appendix A. Using One Fixed
Transformation}\label{appendix-a.-using-one-fixed-transformation}}

Nothing in this appendix is needed for Proposition 2. The appendix
concerns analyses that fix one transformation, and its reference
multiple is a diagnostic, not a condition for identification. As Box
(1979) put it, ``all models are wrong, but some are useful.'' The
question about a transformation is likewise not whether it is right but
whether it serves the research purpose, here identifying the sign of the
treatment effect. A transformation serves this purpose well when the
hidden bias under it is small relative to the largest placebo there,
that is, when \(r(\lambda)\) is small. The anchor has the smallest
\(r(\lambda)\); every other member of \(\Lambda\) is less favorable. In
this appendix \(\lambda\) is the transformation used, fixed in advance,
and \(\lambda_{0}\) the anchor; the question is what happens when
\(\lambda \neq \lambda_{0}\). To isolate the hidden bias that a less
favorable choice of transformation creates, Appendix A.1 supposes that
parallel trends holds exactly under the anchor; Appendix A.2 then turns
to the case in which it holds only approximately there.

\hypertarget{a.1-exact-parallel-trends}{%
\subsubsection{A.1 Exact parallel
trends}\label{a.1-exact-parallel-trends}}

\textbf{Assumption PT(}\(\lambda_{0}\)\textbf{).} \emph{For some}
\(\lambda_{0} \in \Lambda\),
\(h_{\lambda_{0}}\left( Y(0) \right) = a_{g} + b_{t} + \varepsilon\)
\emph{in every cell, including the treated post-treatment cell, where}
\(\varepsilon\) \emph{has the same distribution in every cell. In
addition, the untreated outcome is bounded:}
\(0 < c \leq Y(0) \leq C < \infty\) \emph{with probability one.}

The first part is exact parallel trends under \(\lambda_{0}\). Such a
\(\lambda_{0}\) is the anchor: its hidden bias is zero, so Assumption
MP(\(\lambda_{0}\)) holds with any \(M_{0} \geq 0\). Every interaction
under another transformation \(\lambda\) is created by the change of
transformation alone. The second part ensures that, for each
\(\lambda\), the mean of \(h_{\lambda}\left( Y(0) \right)\) is finite
and changes smoothly. The lower limit matches the use of the Box--Cox
family for positive outcomes, and the upper limit can be as large as one
likes. Unlike a condition on \(\varepsilon\), the range condition does
not depend on the unknown \(\lambda_{0}\).

Write \(\Delta a_{g} = a_{g} - a_{0}\) and
\(\Delta b_{t} = b_{t} - b_{0}\), and define the design factor

\(m = \frac{\left| \Delta a_{2}\Delta b_{2} \right|}{\max\{\left| \Delta a_{1}\Delta b_{1} \right|,\ \left| \Delta a_{1}\Delta b_{2} \right|,\ \left| \Delta a_{2}\Delta b_{1} \right|\}} = \min\{\rho_{a},\ \rho_{b},\ \rho_{a}\rho_{b}\},\quad\quad\rho_{a} = \left| \frac{\Delta a_{2}}{\Delta a_{1}} \right|,\ \ \rho_{b} = \left| \frac{\Delta b_{2}}{\Delta b_{1}} \right|.\)
(A.1)

The ratio \(\rho_{a}\) compares how far the treated group and the
placebo control group lie from the base control group; \(\rho_{b}\)
compares how far the post-treatment period and the far pre-period lie
from the base period. In a 3-by-2 design \(m = \rho_{a}\), and in a
2-by-3 design \(m = \rho_{b}\). The factor \(\kappa\ ( \geq 1)\),
defined in Appendix A.3, measures how unevenly the change of
transformation \(\lambda\) \(\left( \neq \lambda_{0} \right)\) bends the
outcome over the cells.

\textbf{Proposition A.1.} \emph{Under Assumption
PT(}\(\lambda_{0}\)\emph{), let the Box--Cox transformation used be}
\(h_{\lambda}\) \emph{with} \(\lambda \neq \lambda_{0}\). \emph{Then
under} \(h_{\lambda}\):

\emph{(a) every untreated interaction with}
\(\Delta a_{g}\Delta b_{t} \neq 0\), \emph{including the hidden bias}
\(\gamma_{22}(0)\), \emph{is nonzero and has the sign of}
\(\left( \lambda - \lambda_{0} \right)\Delta a_{g}\Delta b_{t}\);

\emph{(b)}
\(m/\kappa \leq \left| \gamma_{22}(0) \right|/P \leq \kappa m\);

\emph{(c) the sign of the treatment effect is identified for every
multiple} \(M_{0}\) \emph{with}
\(\kappa m \leq M_{0} < M_{B}(\lambda)\). \emph{A multiple below}
\(\kappa m\) \emph{is not guaranteed to cover the hidden bias created by
the less favorable transformation.}

In a sample, part (c) is read with the lower bound in place of \(M_{B}(\lambda)\): if \(\kappa m \leq M_{0} < {\widehat{M}}_{B}^{L}(\lambda)\), the sign is identified with confidence at least \(1 - \xi\). Part (b) and the coverage of the bound cannot be chained into one deterministic statement, since the lower bound lies below \(M_{B}(\lambda)\) only with probability at least \(1 - \xi\); and \(\kappa m\) is a reference value whose sampling error is not adjusted for. This \(\kappa\) is unrelated to the cancellation index of Ryu (2026e).

For each cell, plot it at the point \(\left( a_{g},b_{t} \right)\) of
the anchor's group and period effects. Its rectangle has the base cell
\(\left( a_{0},b_{0} \right)\) and the cell itself as opposite corners;
its other two corners are \(\left( a_{g},b_{0} \right)\) and
\(\left( a_{0},b_{t} \right)\), so its four corners are exactly the four
cells that enter the cell's interaction, and its sides are
\(\Delta a_{g}\) and \(\Delta b_{t}\). A less favorable transformation
bends the outcome. Each untreated interaction it creates is the bend at
some point of the cell's rectangle times the rectangle's area:
\(\gamma_{gt}(0) = \Phi''\left( \eta_{gt} \right)\Delta a_{g}\Delta b_{t}\),
where \(\Phi''\) measures the bend and \(\eta_{gt}\) is the value of
\(a + b\) at some point of the rectangle (Appendix C). The ratio of the
hidden bias to a placebo is therefore
\(\gamma_{22}(0)/\gamma_{gt}(0) = \left\lbrack \Phi''\left( \eta_{22} \right)/\Phi''\left( \eta_{gt} \right) \right\rbrack \times \left\lbrack \Delta a_{2}\Delta b_{2}/\left( \Delta a_{g}\Delta b_{t} \right) \right\rbrack\).
If the bend were the same over all the rectangles, the first factor
would be 1, leaving the ratio of the areas, which for the largest
placebo is \(m\); \(\kappa\) bounds the first factor, allowing for the
bend not being quite the same across the cells. Part (a) says that a
less favorable transformation leaves traces throughout the design: it
creates placebos together with the hidden bias. By part (b), the hidden
bias it creates is at most \(\kappa m\) times the largest placebo it
creates, so any multiple of at least \(\kappa m\) covers it, which gives
part (c). At a fixed transformation the sign is thus identified when the
assumed multiple \(M_{0}\) lies in \(\lbrack\kappa m,M_{B}(\lambda))\).
If \(\kappa m \geq M_{B}(\lambda)\), the interval is empty, and no
multiple is guaranteed to cover the created hidden bias and at the same
time identify the sign.

Proposition A.1 also shows how the design matters. The hidden bias is
roughly proportional to the area of the treated cell's rectangle,
\(\left| \Delta a_{2}\Delta b_{2} \right|\), the group placebo to
\(\left| \Delta a_{1}\Delta b_{2} \right|\) and the time placebo to
\(\left| \Delta a_{2}\Delta b_{1} \right|\). The placebos are the only
witnesses of the bend, and the bend distorts each cell in proportion to
the area of its rectangle. When the treated cell's rectangle is smaller
than a placebo cell's, \(m < 1\), and up to the factor \(\kappa\) that
placebo shows more distortion than the treated cell suffers: the
yardstick errs on the safe side. In the opposite case \(m > 1\), and the
yardstick is too short. The base-cell rule of Ryu (2026a) uses this. It
chooses a base control group whose outcome level is close to the treated
group's and a base period just before treatment, so that the treated
cell's rectangle is small, \(m\) is small, and the placebos witness a
less favorable transformation well.

\hypertarget{a.2-approximate-parallel-trends}{%
\subsubsection{A.2 Approximate parallel
trends}\label{a.2-approximate-parallel-trends}}

Suppose now that parallel trends holds only approximately under the
anchor, so that the interactions there, the placebos and the hidden
bias, may be nonzero. What the interactions under the transformation
used contain then depends on whether it is the anchor. Since the anchor
is unknown, the distinction is conceptual, but it shows what
\(r(\lambda)\) measures.

If the transformation used is the anchor, \(\lambda = \lambda_{0}\),
nothing is created. Each placebo and the hidden bias is only the failure
of parallel trends already there, and \(r\left( \lambda_{0} \right)\),
which Assumption MP(\(\lambda_{0}\)) bounds by \(M_{0}\), measures that
failure alone in relative terms.

If it is not the anchor, \(\lambda \neq \lambda_{0}\), every interaction
under it is the sum of two parts, each with its own sign: the failure of
parallel trends already there under the anchor, carried over to
\(\lambda\), and the part created by the change of transformation. Lemma
A.1 makes this precise.

\textbf{Assumption APT(}\(\lambda_{0}\)\textbf{).} \emph{For some}
\(\lambda_{0} \in \Lambda\),
\(h_{\lambda_{0}}\left( Y(0) \right) = a_{g} + b_{t} + \delta_{gt} + \varepsilon\)
\emph{in every cell, including the treated post-treatment cell, where}
\(\varepsilon\) \emph{has the same distribution in every cell,}
\(\delta_{g0} = \delta_{0t} = 0\), \emph{and}
\(0 < c \leq Y(0) \leq C < \infty\) \emph{with probability one.}

The terms \(\delta_{gt}\) are the anchor's own interactions, the failure
of parallel trends there.

\textbf{Lemma A.1.} \emph{Under Assumption APT(}\(\lambda_{0}\)\emph{),
let} \(x_{gt} = a_{g} + b_{t}\) \emph{and}
\(\Phi(x) = E\left\lbrack h_{\lambda}\left( h_{\lambda_{0}}^{- 1}(x + \varepsilon) \right) \right\rbrack\).
\emph{For every} \(\lambda \in \Lambda\) \emph{and every cell}
\((g,t)\), \emph{the untreated interaction under} \(\lambda\) \emph{is}
\(\gamma_{gt}(0;\lambda) = n_{gt} + o_{gt}\), \emph{where}

\[n_{gt} = \Phi\left( x_{gt} \right) - \Phi\left( x_{g0} \right) - \Phi\left( x_{0t} \right) + \Phi\left( x_{00} \right),\quad\quad o_{gt} = \Phi\left( x_{gt} + \delta_{gt} \right) - \Phi\left( x_{gt} \right).\]

\emph{(a) The created parts} \(n_{gt}\) satisfy Proposition A.1(a) and
(b), with \(\Delta a_{g}\) \emph{and} \(\Delta b_{t}\) \emph{computed
from} \(x\). \emph{(b) The original part} \(o_{gt}\) \emph{has the sign
of} \(\delta_{gt}\), \emph{and}
\(\underline{k}\prime\left| \delta_{gt} \right| \leq \left| o_{gt} \right| \leq \overline{k}\prime\left| \delta_{gt} \right|\),
\emph{where} \(\underline{k}\prime\) \emph{and} \(\overline{k}\prime\)
\emph{are the smallest and largest values of}
\(\Phi\prime(x) = E\left\lbrack Y_{x}^{\lambda - \lambda_{0}} \right\rbrack > 0\)
over the interval of cell values (Appendix C). (c) At
\(\lambda = \lambda_{0}\), \(n_{gt} = 0\) \emph{and}
\(o_{gt} = \delta_{gt}\).

The split rests on Assumption APT(\(\lambda_{0}\)), in which the error
has the same distribution in every cell. If the spread of the outcome
differed across cells, a change of transformation would create
interactions from that difference too, and the line between the original
and the created parts would no longer be well defined. Approximate
parallel trends raises a practical question: can the design factor \(m\)
of (A.1) still be computed from the data? It can. The factor \(m\)
depends only on the anchor's group and period effects, \(\Delta a_{g}\)
\emph{and} \(\Delta b_{t}\). The anchor's own interactions
\(\delta_{gt}\) are measured against the base row and the base column,
so they are zero there, \(\delta_{g0} = \delta_{0t} = 0\). The means of
the base-row and base-column cells under a candidate anchor therefore
contain no \(\delta_{gt}\): \(\Delta a_{g}\) is the difference between
cell \((g,0)\) and the base cell, and \(\Delta b_{t}\) the difference
between cell \((0,t)\) and the base cell. The unknown \(\delta_{gt}\) of
the interior cells is never needed, so the reference multiple of
Appendix A.3 can still be computed. The factor \(\kappa\) is different.
It uses the largest and the smallest of the levels of all nine cells,
and the levels of the interior cells include \(\delta_{gt}\). A small
\(\delta_{gt}\) moves these levels only slightly and so changes
\(\kappa\) little; it matters only when it is large relative to the
spread of the levels. On the normalized scale used for display (footnote
to Section 6.2) the slope \(\Phi\prime\) is close to one, so the
original part keeps roughly its size. The created part is roughly
proportional to the distance between \(\lambda\) and the anchor and can
reverse the sign of the whole interaction, as Proposition A.1(a)
implies. The parts are added with their signs, and absolute values are
taken only after the sum: \(P(\lambda)\) is the largest of the sums in
absolute value, and \(r(\lambda)\) is the hidden bias, also a sum, in
absolute value divided by \(P(\lambda)\). The sign is identified
whenever the assumed multiple covers this ratio and stays below the
multiplier. Whether the parts add up or offset each other matters only
for how large a multiple is plausible; the rule for identifying the sign
is unchanged.

Each part also has its own ratio: the original hidden bias relative to
the largest original placebo, and the created hidden bias relative to
the largest created placebo, which Proposition A.1 bounds by
\(\kappa m\). The ratio \(r(\lambda)\) lies between the two only when
the same placebo cell is the largest throughout and the parts point the
same way, both in that cell and in the treated cell. When the parts
offset each other in the treated cell, \(r(\lambda)\) falls. When they
offset in the cell of the largest placebo, the yardstick shortens, and
\(r(\lambda)\) and \(M_{B}(\lambda)\) both rise. Thus, when
\(\lambda \neq \lambda_{0}\), \(r(\lambda)\) mixes the failure of
parallel trends with the effect of the transformation, and the two parts
cannot be observed separately.

\hypertarget{a.3-the-reference-multiple-and-the-check}{%
\subsubsection{A.3 The reference multiple and the
check}\label{a.3-the-reference-multiple-and-the-check}}

Since the anchor is unknown, \(m\) and \(\kappa\) are computed for every
candidate anchor \(\lambda_{0}\) in \(\Lambda\) (see Computation below).
If the candidate is the transformation used itself, nothing is created
and its contribution is zero. Let \(\underline{k}\) and \(\overline{k}\)
be the smallest and largest values of \(|\Phi''|\) over the interval of
cell values (Appendix C), and \(\kappa = \overline{k}/\underline{k}\).
Here \(x\) indexes cells, not individual observations: individual
variation enters only through \(\varepsilon\), over which \(\Phi\)
averages. By Lemma C.1,
\(\left| \Phi''(x) \right| = \left| \lambda - \lambda_{0} \right|\, E\left\lbrack Y_{x}^{\lambda - 2\lambda_{0}} \right\rbrack\),
which is monotone in \(x\), so \(\kappa\) is the ratio of its values at
the smallest and the largest cell value. Let the level of a cell be the
outcome, in original units such as packs, that corresponds to the cell's
value \(x_{gt}\) on the candidate anchor's scale: the geometric mean of
the cell when the candidate is the log, and the ordinary mean when it is
the level. Let \(L_{\max}\) and \(L_{\min}\) be the largest and the
smallest of the nine cell levels, not of the ordinary cell means.
Replacing \(Y_{x}\) by the level of the cell gives

\(\kappa \approx \left( \frac{L_{\max}}{L_{\min}} \right)^{\left| \lambda - 2\lambda_{0} \right|}.\)
(A.2)

When the candidate is the log, \(\lambda_{0} = 0\), the error enters
multiplicatively, \(Y_{x} = e^{x}e^{\varepsilon}\), the factor that
depends on \(\varepsilon\) cancels in the ratio, and (A.2) holds
exactly. Otherwise (A.2) is an approximation: it ignores the spread of
the outcome within cells that comes from \(\varepsilon\). For each
candidate, \(\kappa\) thus depends only on how widely the nine cell
levels spread: if they are close to one another, \(\kappa\) is close to
1. It grows with \(\left| \lambda - 2\lambda_{0} \right|\), not with the
distance \(\left| \lambda - \lambda_{0} \right|\). If the cell levels
range over a factor of 1.5, for example, \(\kappa\) is 1.5 when the log
is the anchor and the level is used, but about 2.3 when the level is the
anchor and the log is used.

The reference multiple is the largest \(\kappa m\) over the candidate
anchors:
\(R(\lambda) = \max\{\kappa m:\lambda_{0} \in \Lambda,\ \lambda_{0} \neq \lambda\}\).
This maximum is the only place where \(\kappa m\) is profiled over
\(\Lambda\). Since \(\kappa\) is approximated unless the candidate is
the log, \(R(\lambda)\) is a guide to the size of the created part, not
a guaranteed bound. A conservative bound follows from the range of the
outcome, \(\kappa \leq (C/c)^{\left| \lambda - 2\lambda_{0} \right|}\),
but it tends to be far too large to be useful. \(R(\lambda)\) is defined
by the population cell means; the sample cell means give the estimate
\(\widehat{R}(\lambda)\). To see what it measures, suppose the log is
fixed but parallel trends in fact holds in packs. Seen in log points,
this looks like a failure of parallel trends in logs. By Proposition
A.1, the hidden bias the log creates is at most \(\kappa m\) times the
largest placebo it creates, both in log points. Comparing the reference
multiple with the bound then indicates whether the analysis in logs
could cover this possibility. It is an indication, not a certification:
\(R(\lambda)\) is exact only when the candidate anchor is the log, it
covers only the created part, and it is itself estimated.

When one transformation \(\lambda\) is used, it is fixed before
estimation, together with the claimed sign and \(\Lambda\). A positive
bound \({\widehat{M}}_{B}^{L}(\lambda)\) then says, with confidence
\(1 - \xi\), that the sign is identified for any hidden bias below
\({\widehat{M}}_{B}^{L}(\lambda)\) times the largest placebo, both under
\(\lambda\). The check compares this bound with
\(\widehat{R}(\lambda)\). In the benchmark in which parallel trends
holds exactly under the anchor, it reads as follows. If
\({\widehat{M}}_{B}^{L}(\lambda) > \widehat{R}(\lambda)\), the sign is
identified for any multiple of at least \(\widehat{R}(\lambda)\) and
below \({\widehat{M}}_{B}^{L}(\lambda)\), even if the transformation
used is less favorable. If
\({\widehat{M}}_{B}^{L}(\lambda) \leq \widehat{R}(\lambda)\), the bound
may not cover the hidden bias that using \(\lambda\) rather than the
anchor could create, so the analysis at \(\lambda\) alone gives no guarantee for the sign of the treatment effect. We call the interval from \(\widehat{R}(\lambda)\) to \({\widehat{M}}_{B}^{L}(\lambda)\) the window: it is open when \({\widehat{M}}_{B}^{L}(\lambda) > \widehat{R}(\lambda)\) and closed otherwise. If the bound is zero,
the data do not support the sign, even if parallel trends holds exactly
under \(\lambda\). Outside this benchmark the two ratios measure
different things, and the comparison is only a guide; a bound below the
reference multiple is still a warning, since the bound then falls short
even in the benchmark case. \(\widehat{R}(\lambda)\) is reported as a
point estimate. Since the reference multiple is only a guide, this paper
does not pursue inference that accounts for its sampling uncertainty.

At the anchor, \(r\left( \lambda_{0} \right)\) measures the failure of
parallel trends alone. Whether the anchor calls for a smaller or a
larger multiple than another transformation depends on how the original
and the created parts fall on the treated and the placebo cells. Since
the anchor is unknown, this comparison is conceptual.

The reference multiple is useful despite these limits: it measures, in
the units of the placebos, what choosing a transformation risks, and it
separates the effect of the design, through \(m\), from the bend of the
transformation, through \(\kappa\).

Two cautions apply. First, the transformation must be chosen in advance
on substantive grounds, such as an outcome that changes proportionally,
and not by choosing the one under which the placebos are smallest.
Second, a larger bound does not necessarily show that a transformation
is better: a created hidden bias that points in the claimed direction
inflates the multiplier, and so does a shortened yardstick. The
reference multiple, computed as if every placebo were created by the
transformation alone, does not see this offsetting and may understate
the multiple needed even to cover the created hidden bias, so that
passing the check is then no guarantee. Proposition 2, which does not
use the reference multiple, is unaffected.

\emph{Computation.} For the fixed transformation \(\lambda\), the
reference multiple is computed as follows, for each candidate
\(\lambda_{0} \in \Lambda\) other than \(\lambda\). First, the outcome
is transformed by \(h_{\lambda_{0}}\), and \({\bar{y}}_{gt}\) denotes
the sample mean of the transformed outcome in cell \((g,t)\). The
treated cell's untreated mean cannot be observed. Since the reference
multiple asks what would follow if \(\lambda_{0}\) were the anchor
satisfying parallel trends exactly, it is set to
\({\bar{y}}_{20} + {\bar{y}}_{02} - {\bar{y}}_{00}\), the value implied
by parallel trends under \(\lambda_{0}\); it is needed only for the
treated cell's untreated level. Next,
\(\Delta a_{g} = {\bar{y}}_{g0} - {\bar{y}}_{00}\) and
\(\Delta b_{t} = {\bar{y}}_{0t} - {\bar{y}}_{00}\) give \(m\) by (A.1).
Finally, the nine cell means are carried back to the original units by
\(h_{\lambda_{0}}^{- 1}\), which gives the cell levels, and \(\kappa\)
is computed by (A.2). The estimate \(\widehat{R}(\lambda)\) is the
largest \(\kappa m\) over the candidates, computed from these sample
cell means.

\hypertarget{a.4-the-two-applications}{%
\subsubsection{A.4 The two
applications}\label{a.4-the-two-applications}}

Table A.1 applies the check to the two illustrations of Section 6.2, at
the log and at the level. In Proposition 99 the West coding passes at
both, while the non-West coding fails at both; yet the smallest bound
over \(\Lambda\) still supports the sign under that coding, for any
multiple below 1.15, since Proposition 2 needs no such check. In Card
and Krueger (1994) the check fails under both codings. Under the area-1
coding \(m\) is about 1.65: New Jersey lies farther from area 1 than
area 2 does, so the placebo understates what a less favorable
transformation would do to the treated cell. Computing \(\kappa\)
directly from its definition, rather than by (A.2), changes the
reference multiples for Proposition 99 somewhat, to 0.89 and 4.05 at the
log and 0.36 and 1.87 at the level, but no comparison. The two applications contrast sharply. In Proposition 99 under the West coding the window is open: at the log the bound, 1.98, lies well above \(\widehat{R}\), 0.72, so the certificate survives even the hidden bias that a less favorable transformation could create. With the log and the West base, the two natural choices, Proposition 99 is especially robust: its lower bounds are 1.98, 1.70 and 1.21 with normal, bootstrap and Conley--Taber critical values (Ryu, 2026b), all above 0.72. In Card and Krueger under the area-1 coding the window is closed: the bound, 0.53 at the log, lies below the reference multiple, 3.65, so the certificate cannot be separated from what the transformation alone could produce. Under the other two codings both windows are closed as well.

\needspace{18\baselineskip}

Table A.1. The check against a less favorable transformation in the two
applications

\begin{longtable}[]{@{}
  >{\raggedright\arraybackslash}p{(\columnwidth - 8\tabcolsep) * \real{0.5410}}
  >{\raggedright\arraybackslash}p{(\columnwidth - 8\tabcolsep) * \real{0.1148}}
  >{\raggedright\arraybackslash}p{(\columnwidth - 8\tabcolsep) * \real{0.1148}}
  >{\raggedright\arraybackslash}p{(\columnwidth - 8\tabcolsep) * \real{0.1148}}
  >{\raggedright\arraybackslash}p{(\columnwidth - 8\tabcolsep) * \real{0.1148}}@{}}
\toprule\noalign{}
\begin{minipage}[b]{\linewidth}\raggedright
Application, base control group
\end{minipage} & \begin{minipage}[b]{\linewidth}\raggedright
Log: \({\widehat{M}}_{B}^{L}\)
\end{minipage} & \begin{minipage}[b]{\linewidth}\raggedright
Log: \(\widehat{R}\)
\end{minipage} & \begin{minipage}[b]{\linewidth}\raggedright
Level: \({\widehat{M}}_{B}^{L}\)
\end{minipage} & \begin{minipage}[b]{\linewidth}\raggedright
Level: \(\widehat{R}\)
\end{minipage} \\
\midrule\noalign{}
\endhead
\bottomrule\noalign{}
\endlastfoot
Proposition 99, West & 1.98 & 0.72 & 0.71 & 0.35 \\
Proposition 99, non-West & 2.32 & 3.35 & 1.15 & 1.81 \\
Card and Krueger, area 1 & 0.53 & 3.65 & 0.65 & 2.21 \\
Card and Krueger, area 2 & 0 & 1.00 & 0 & 0.74 \\
\end{longtable}

\emph{Note:} Normal bounds at \(\xi = 0.05\). \(\widehat{R}\): the
largest estimated \(\kappa m\) over the candidate anchors
\(\lambda_{0} \in \Lambda\) other than the transformation used, with
\(\kappa\) from (A.2).

\hypertarget{appendix-b.-monte-carlo-design}{%
\subsection{Appendix B. Monte Carlo
Design}\label{appendix-b.-monte-carlo-design}}

Both designs have three groups and three periods, with 400 independent
units in each cell.

\emph{Design L.}
\(\log y = a_{g} + b_{t} + \delta_{gt} + \sigma\varepsilon\), with
\(\varepsilon\) standard normal, group effects \(a_{0} = 0\),
\(a_{1} = 0.5\), \(a_{2} = 1\) and period effects \(b_{0} = 0\),
\(b_{1} = 0.1\), \(b_{2} = 0.2\). The placebo interactions are
\(\delta_{11} = 0.10\), \(\delta_{12} = - 0.06\) and
\(\delta_{21} = 0.05\), the treatment interaction is
\(\delta_{22} = - 0.30\), and \(\delta_{gt}\) is zero elsewhere. Low
precision has \(\sigma = 0.8\) and high precision \(\sigma = 0.2\).

\emph{Design G.} \(y\) is gamma-distributed. A gamma distribution has
two parameters, a shape \(\alpha\) and a scale \(\theta\), and its mean
is \(\alpha\theta\). Here the shape is set directly and the scale
through the mean: the mean in cell \((g,t)\) is
\(A_{g} + B_{t} + D_{gt}\), so
\(\theta_{gt} = \left( A_{g} + B_{t} + D_{gt} \right)/\alpha\), with
\(A_{0} = 10\), \(A_{1} = 15\), \(A_{2} = 20\), \(B_{0} = 0\),
\(B_{1} = 2\), \(B_{2} = 4\), placebo interactions \(D_{11} = 1.0\),
\(D_{12} = - 0.6\) and \(D_{21} = 0.5\), treatment interaction
\(D_{22} = - 3.0\), and \(D_{gt}\) zero elsewhere. Low precision has
\(\alpha = 2\) and high precision \(\alpha = 50\). In Table 2 these
settings give the binding placebo a \(t\)-statistic of about 1 at low
precision and about 5 at high precision, in both designs.

In both designs the true profile of the multiplier is computed in three
steps. First, \(E\lbrack y^{\lambda}\rbrack\) is obtained in each cell
\((g,t)\) by integrating over the error distribution:
\(E\left\lbrack y^{\lambda} \right\rbrack = \exp\left( \lambda\mu_{gt} + \lambda^{2}\sigma^{2}/2 \right)\)
in Design L, with \(\mu_{gt}\) the mean of \(\log y\), and
\(E\left\lbrack y^{\lambda} \right\rbrack = \theta_{gt}^{\lambda}\Gamma(\alpha + \lambda)/\Gamma(\alpha)\)
in Design G. Second, the cell mean of \(y^{(\lambda)}\) is
\(\left( E\lbrack y^{\lambda}\rbrack - 1 \right)/\lambda\), and for
\(\lambda = 0\) the mean of \(\log y\), which is \(\mu_{gt}\) in Design
L and \(\psi(\alpha) + \log\theta_{gt}\) in Design G, with \(\psi\) the
digamma function. Third, the true interactions under \(\lambda\) are
computed from these nine cell means, and the true multiplier from
them.\footnote{In both designs the error enters \(y\) multiplicatively:
  \(y\) is a cell-specific level times a factor with the same
  distribution in every cell, \(e^{\sigma\varepsilon}\) in Design L and
  a gamma variable with shape \(\alpha\) and scale 1 in Design G. The
  moment of that factor, \(e^{\lambda^{2}\sigma^{2}/2}\) or
  \(\Gamma(\alpha + \lambda)/\Gamma(\alpha)\), multiplies
  \(E\lbrack y^{\lambda}\rbrack\) alike in every cell, so it rescales
  every interaction by the same factor and cancels in the multiplier,
  and the true profile is the same at both levels of precision. A common
  error distribution is not enough for this. Under Assumption
  PT(\(\lambda_{0}\)) of Appendix A.1 the error is added on the scale of
  the anchor, and it enters \(y\) multiplicatively only when the anchor
  is the log, which is why (A.2) is exact only then.} The claimed sign
is negative.

\emph{The treatment interaction.} In the general case of Table 2,
\(\delta_{22}\) (\(D_{22}\) in Design G) is the treatment effect plus a
hidden bias. In the boundary case of Table 3 it is all hidden bias, and
\(\theta(\lambda) = 0\) under every \(\lambda\).

\hypertarget{appendix-c.-proofs}{%
\subsection{Appendix C. Proofs}\label{appendix-c.-proofs}}

\hypertarget{c.1-proofs-for-the-main-text}{%
\subsubsection{C.1 Proofs for the main
text}\label{c.1-proofs-for-the-main-text}}

\emph{Proof of Proposition 1.} Let \(F_{1}\) and \(F_{0}\) be the
distribution functions of \(Y(1)\) and \(Y(0)\) in the treated
post-treatment cell, supported in \(\lbrack c,C\rbrack\) with \(c > 0\).
For the Box--Cox transformation \(h_{\lambda}\), integration by parts
gives

\[\theta(\lambda) = \int_{c}^{C}h_{\lambda}\prime(y)\left\{ F_{0}(y) - F_{1}(y) \right\}\, dy,\quad\quad h_{\lambda}\prime(y) = y^{\lambda - 1}.\]

Parts (a) and (b) of Proposition 1 both rest on this representation and
on the form of \(h_{\lambda}\prime(y) = y^{\lambda - 1}\): part (a) uses
that \(h_{\lambda}\) is increasing and concave for every
\(\lambda \in \lbrack 0,1\rbrack\), and part (b) that
\(y^{\lambda - 1}\), as a function of \((\lambda,y)\), shifts weight
toward higher outcomes as \(\lambda\) rises.

\begin{enumerate}
\def\labelenumi{(\alph{enumi})}
\tightlist
\item
  Write
  \(D(y) = \int_{c}^{y}\left\{ F_{0}(s) - F_{1}(s) \right\}\, ds\).
  Integrating by parts once more,
\end{enumerate}

\[\theta(\lambda) = h_{\lambda}\prime(C)D(C) + \int_{c}^{C}\left\{ - h_{\lambda}''(y) \right\} D(y)\, dy,\quad\quad - h_{\lambda}''(y) = (1 - \lambda)y^{\lambda - 2}.\]

Second-order dominance of \(Y(1)\) over \(Y(0)\) means \(D(y) \geq 0\)
for every \(y\). Since \(h_{\lambda}' > 0\) and
\(- h_{\lambda}'' \geq 0\) for every \(\lambda \in \lbrack 0,1\rbrack\),
both terms are nonnegative, so \(\theta(\lambda) \geq 0\) for every
\(\lambda\); if \(Y(1)\) is dominated, \(\theta(\lambda) \leq 0\) for
every \(\lambda\). It is here that the restriction of the family to
\(\lbrack 0,1\rbrack\) is used: every member is increasing and concave.
First-order dominance, \(F_{1} \leq F_{0}\), implies second-order
dominance.

\begin{enumerate}
\def\labelenumi{(\alph{enumi})}
\setcounter{enumi}{1}
\tightlist
\item
  Let \(G = F_{0} - F_{1}\) change sign at most once, at \(y^{*}\), and
  suppose first that \(G \leq 0\) below \(y^{*}\) and \(G \geq 0\) above
  it. The weight \(y^{\lambda - 1}\) is positive, so dividing
  \(\theta(\lambda)\) by the weight at the crossing point,
  \(y^{*\,\lambda - 1}\), does not change its sign:
\end{enumerate}

\[\psi(\lambda) = \frac{\theta(\lambda)}{y^{*\,\lambda - 1}} = \int_{c}^{C}\left( \frac{y}{y^{*}} \right)^{\lambda - 1}G(y)\, dy.\]

Differentiating under the integral sign, which the bounded support
allows,

\[\psi'(\lambda) = \int_{c}^{C}\log\left( \frac{y}{y^{*}} \right)\left( \frac{y}{y^{*}} \right)^{\lambda - 1}G(y)\, dy \geq 0,\]

since \(\log(y/y^{*})\) and \(G(y)\) are both nonpositive below
\(y^{*}\) and both nonnegative above it. As \(\lambda\) rises, the
weight on outcomes above the crossing point grows relative to the weight
on those below it. The positive part of the integral, from outcomes
above \(y^{*}\), therefore gains relative to the negative part, from
outcomes below it. Hence \(\psi\) is nondecreasing, and \(\theta\),
which has the sign of \(\psi\), changes sign at most once, from negative
to positive. If \(G\) crosses the other way, \(\psi\) is nonincreasing,
and \(\theta\) changes sign at most once, from positive to negative.
Without a crossing, \(G\) has one sign, and so does \(\theta\) under
every \(\lambda\). Either way, a strict common sign at \(\lambda = 0\)
and \(\lambda = 1\) rules out any change in between, since a change
would have to be undone. \(▫\)

\emph{Proof of Proposition 2.} Let \(\lambda_{0} \in \Lambda\) be the
anchor, a member at which \(r(\lambda)\) attains its minimum; by
Assumption MP(\(\lambda_{0}\)),
\(r\left( \lambda_{0} \right) \leq M_{0}\), that is,
\(\left| \gamma_{22}\left( 0;\lambda_{0} \right) \right| \leq M_{0}P\left( \lambda_{0} \right)\).
With probability at least \(1 - \xi\) in large samples,
\(M_{B}\left( \lambda_{0} \right) \geq {\widehat{M}}_{B}^{L}\left( \lambda_{0} \right) \geq \min_{\lambda \in \Lambda}{\widehat{M}}_{B}^{L}(\lambda)\).
On this event, if the smallest bound exceeds \(M_{0}\), then
\(M_{0} < \min_{\Lambda}{\widehat{M}}_{B}^{L} \leq M_{B}\left( \lambda_{0} \right)\).
Since the bound is one-sided in the direction of the claimed sign, the
treatment interaction under \(\lambda_{0}\) then has the claimed sign
and exceeds \(M_{0}P\left( \lambda_{0} \right)\) in absolute value.
Hence it exceeds the hidden bias, and
\(\theta\left( \lambda_{0} \right)\) has the claimed sign. By
Proposition 1 so does \(\theta(\lambda)\) for every \(\lambda\). \(▫\)

\emph{Proof of Proposition 3.} Write \(\widetilde{Y}(1) = Y(1)/d\). For
every Box--Cox \(h_{\lambda}\) and \(y > 0\),
\(h_{\lambda}(y/d) = d^{- \lambda}h_{\lambda}(y) + \left( d^{- \lambda} - 1 \right)/\lambda\),
or \(\log y - \log d\) if \(\lambda = 0\), and
\(h_{\lambda}(dy) = d^{\lambda}h_{\lambda}(y) + \left( d^{\lambda} - 1 \right)/\lambda\).
Hence
\(h_{\lambda}\left( \widetilde{Y}(1) \right) - h_{\lambda}\left( Y(0) \right) = d^{- \lambda}\left\lbrack h_{\lambda}\left( Y(1) \right) - h_{\lambda}\left( dY(0) \right) \right\rbrack\),
so the effect on \(\widetilde{Y}\),
\(h_{\lambda}\left( \widetilde{Y}(1) \right) - h_{\lambda}\left( Y(0) \right)\),
and
\(E\left\lbrack h_{\lambda}\left( Y(1) \right) \right\rbrack - E\left\lbrack h_{\lambda}\left( dY(0) \right) \right\rbrack\)
have the same sign. Dividing the treated group's post-treatment outcomes
by \(d\) changes only its observed outcome; the untreated outcomes, and
with them the placebos, the hidden bias and Assumption
MP(\(\lambda_{0}\)), are unchanged. Proposition 2, applied to the
outcome with \(\widetilde{Y}(1)\) in place of \(Y(1)\), gives the
result. \(▫\)

\hypertarget{c.2-proofs-for-appendix-a}{%
\subsubsection{C.2 Proofs for Appendix
A}\label{c.2-proofs-for-appendix-a}}

Under Assumption PT(\(\lambda_{0}\)), write \(x_{gt} = a_{g} + b_{t}\)
for the value of cell \((g,t)\), so that
\(h_{\lambda_{0}}\left( Y(0) \right) = x_{gt} + \varepsilon\) in that
cell. Let \(I_{x} = \lbrack x_{\min},x_{\max}\rbrack\) be the closed
interval of real numbers between the smallest and the largest of the
nine cell values \(x_{gt}\). Although the cell values are nine fixed
numbers, \(\Phi\) below is a function of a real variable, and the proofs
use it, and its derivatives, at every point of \(I_{x}\). The rectangle
of cell \((g,t)\) is
\(R_{gt} = \{(u,v):u\text{ between }a_{0}\text{ and }a_{g},\ v\text{ between }b_{0}\text{ and }b_{t}\}\);
its corners have sums \(u + v\) equal to \(x_{00}\), \(x_{g0}\),
\(x_{0t}\) and \(x_{gt}\). The range condition on \(Y(0)\) restricts the
error: since
\(Y(0) = h_{\lambda_{0}}^{- 1}\left( x_{gt} + \varepsilon \right)\) lies
in \(\lbrack c,C\rbrack\) in every cell and \(\varepsilon\) has the same
distribution in every cell, \(\varepsilon\) lies in
\(\lbrack h_{\lambda_{0}}(c) - x_{\min},\ h_{\lambda_{0}}(C) - x_{\max}\rbrack\)
with probability one. Here
\(Y_{x} = h_{\lambda_{0}}^{- 1}(x + \varepsilon)\) is the untreated
outcome of a hypothetical cell with value \(x\). Assumption
PT(\(\lambda_{0}\)) bounds it only at the nine actual cell values; the
proof extends the bound to every \(x\) in \(I_{x}\), where \(\Phi''\) is
evaluated.

\textbf{Lemma C.1.} \emph{Let}
\(\varphi = h_{\lambda} \circ h_{\lambda_{0}}^{- 1}\) \emph{and}
\(\Phi(x) = E\left\lbrack \varphi(x + \varepsilon) \right\rbrack\).
\emph{Under Assumption PT(}\(\lambda_{0}\)\emph{),} \(\Phi\) \emph{is
twice continuously differentiable on} \(I_{x}\), \emph{with}
\(\Phi''(x) = E\left\lbrack \varphi''(x + \varepsilon) \right\rbrack = \left( \lambda - \lambda_{0} \right)E\left\lbrack Y_{x}^{\lambda - 2\lambda_{0}} \right\rbrack\),
\emph{where} \(Y_{x} = h_{\lambda_{0}}^{- 1}(x + \varepsilon)\).

\emph{Proof.} Since \(dY_{x}/dx = Y_{x}^{1 - \lambda_{0}}\), direct
differentiation gives
\(\varphi\prime(x + \varepsilon) = Y_{x}^{\lambda - \lambda_{0}}\) and
\(\varphi''(x + \varepsilon) = \left( \lambda - \lambda_{0} \right)Y_{x}^{\lambda - 2\lambda_{0}}\),
while
\(\varphi(x + \varepsilon) = \left( Y_{x}^{\lambda} - 1 \right)/\lambda\),
or \(\log Y_{x}\) if \(\lambda = 0\).

\emph{A common bound.} At the two ends of \(I_{x}\), derivatives are
one-sided. For each \(\varepsilon\) in the support of its distribution,
\(Y_{x}\) is increasing in \(x\), so for \(x \in I_{x}\) it lies between
its values at the two ends of \(I_{x}\). These are untreated outcomes of
the cells with the smallest and the largest value, so with probability
one they lie in \(\lbrack c,C\rbrack\) by Assumption
PT(\(\lambda_{0}\)). On \(\lbrack c,C\rbrack\), \(|\varphi|\),
\(|\varphi\prime|\) and \(|\varphi''|\) at \(x + \varepsilon\) are
continuous functions of \(Y_{x}\), so they are all bounded by one
constant \(G\), which depends neither on \(x\) nor on \(\varepsilon\).

\emph{Differentiation under the expectation.} By the dominated
convergence theorem, \(\Phi\) is twice continuously differentiable on
\(I_{x}\), with
\(\Phi\prime(x) = E\left\lbrack \varphi\prime(x + \varepsilon) \right\rbrack\)
and
\(\Phi''(x) = E\left\lbrack \varphi''(x + \varepsilon) \right\rbrack\),
provided two conditions hold: (i) for each \(\varepsilon\),
\(\varphi(x + \varepsilon)\) is twice continuously differentiable in
\(x\); and (ii) \(|\varphi\prime|\) and \(|\varphi''|\) at
\(x + \varepsilon\) are bounded by an integrable function of
\(\varepsilon\) that does not depend on \(x\). Condition (i) holds
because \(\varphi\) is smooth on positive values, and condition (ii)
holds with the constant \(G\), which also makes \(\Phi\) itself finite.
Continuity of \(\Phi''\) on \(I_{x}\) is what the proof of Proposition
A.1 needs: for every point \((u,v)\) of a cell's rectangle, \(u + v\)
lies in \(I_{x}\), since it lies between the sums at the rectangle's
corners, which are cell values. \(▫\)

\emph{Proof of Proposition A.1.} The function \(\Phi\) depends on the
unknown anchor and on the distribution of \(\varepsilon\); it is a
device of the proof and is never computed. The proof gives a bound,
\(\kappa m\), that depends on \(\lambda_{0}\), and in practice this
bound is evaluated for every candidate anchor. Under Assumption
PT(\(\lambda_{0}\)) the untreated cell means under transformation
\(\lambda\) are \(\Phi\left( x_{gt} \right)\). Each untreated
interaction is therefore a difference-in-differences of \(\Phi\):

\(\gamma_{gt}(0) = \Phi\left( x_{gt} \right) - \Phi\left( x_{g0} \right) - \Phi\left( x_{0t} \right) + \Phi\left( x_{00} \right) = \int_{a_{0}}^{a_{g}}{\int_{b_{0}}^{b_{t}}\Phi}''(u + v)\, dv\, du.\)
(C.1)

By Lemma C.1, \(\Phi''\) is continuous and has the sign of
\(\lambda - \lambda_{0}\). For every \((u,v) \in R_{gt}\), \(u + v\)
lies between the smallest and the largest of the four corner sums, which
are cell values, so \(\underline{k} \leq |\Phi''| \leq \overline{k}\) on
every rectangle. By the mean value theorem for integrals there is a
value \(\eta_{gt}\) in that range such that
\(\gamma_{gt}(0) = \Phi''\left( \eta_{gt} \right)\Delta a_{g}\Delta b_{t}\).
Hence \(\gamma_{gt}(0)\) has the sign of
\(\left( \lambda - \lambda_{0} \right)\Delta a_{g}\Delta b_{t}\), and
\(\underline{k}\left| \Delta a_{g}\Delta b_{t} \right| \leq \left| \gamma_{gt}(0) \right| \leq \overline{k}\left| \Delta a_{g}\Delta b_{t} \right|\),
which gives (a). For (b),
\(\left| \gamma_{22}(0) \right| \leq \overline{k}\left| \Delta a_{2}\Delta b_{2} \right|\)
and \(P \geq \underline{k}\max\left| \Delta a_{g}\Delta b_{t} \right|\)
give the upper inequality, and the reverse inequalities give the lower
one. Part (c) follows from (b), the definition of Assumption MP, and the
identification of the sign under Assumption MP when \(M_{0} < M_{B}\).
The second expression for \(m\) follows on dividing the numerator by
each term of the denominator. \(▫\)

\emph{Proof of Lemma A.1.} The cell mean of
\(h_{\lambda}\left( Y(0) \right)\) is
\(\Phi\left( x_{gt} + \delta_{gt} \right)\). Since \(\delta_{gt}\) is
zero in the base row and column, the interaction is
\(\Phi\left( x_{gt} + \delta_{gt} \right) - \Phi\left( x_{g0} \right) - \Phi\left( x_{0t} \right) + \Phi\left( x_{00} \right)\),
and adding and subtracting \(\Phi\left( x_{gt} \right)\) gives the
decomposition. Part (a): \(n_{gt}\) is the interaction that \(\Phi\)
would give if the anchor's cell values were exactly additive,
\(x_{gt} = a_{g} + b_{t}\), without \(\delta_{gt}\). This is the setting
of Proposition A.1, and its proof applies unchanged, with \(I_{x}\)
widened to include the values \(x_{gt} + \delta_{gt}\), whose outcomes
also lie in \(\lbrack c,C\rbrack\). Part (b): by the mean value theorem,
\(o_{gt} = \Phi\prime\left( \widetilde{x} \right)\delta_{gt}\) for some
\(\widetilde{x}\) between \(x_{gt}\) and \(x_{gt} + \delta_{gt}\), and
\(\Phi\prime(x) = E\left\lbrack Y_{x}^{\lambda - \lambda_{0}} \right\rbrack > 0\)
by the argument of Lemma C.1. Part (c): at \(\lambda = \lambda_{0}\) the
transformation does not change, \(\varphi\) is the identity, and
\(\Phi(x) = x + E\lbrack\varepsilon\rbrack\) is linear, so
\(n_{gt} = 0\) and \(o_{gt} = \delta_{gt}\). \(▫\)

\hypertarget{references}{%
\subsection{References}\label{references}}

Abadie, Alberto. 2021. ``Using Synthetic Controls: Feasibility, Data
Requirements, and Methodological Aspects.'' \emph{Journal of Economic
Literature} 59(2): 391--425.

Abadie, Alberto, Alexis Diamond, and Jens Hainmueller. 2010. ``Synthetic
Control Methods for Comparative Case Studies: Estimating the Effect of
California's Tobacco Control Program.'' \emph{Journal of the American
Statistical Association} 105(490): 493--505.

Abadie, Alberto, Alexis Diamond, and Jens Hainmueller. 2015.
``Comparative Politics and the Synthetic Control Method.''
\emph{American Journal of Political Science} 59(2): 495--510.

Aczél, János. 1966. \emph{Lectures on Functional Equations and Their
Applications}. New York: Academic Press.

Arkhangelsky, Dmitry, Susan Athey, David A. Hirshberg, Guido W. Imbens,
and Stefan Wager. 2021. ``Synthetic Difference-in-Differences.''
\emph{American Economic Review} 111(12): 4088--4118.

Athey, Susan. 2002. ``Monotone Comparative Statics under Uncertainty.''
\emph{Quarterly Journal of Economics} 117(1): 187--223.

Athey, Susan, and Guido W. Imbens. 2006. ``Identification and Inference
in Nonlinear Difference-in-Differences Models.'' \emph{Econometrica}
74(2): 431--497.

Ben-Michael, Eli, Avi Feller, and Jesse Rothstein. 2021. ``The Augmented
Synthetic Control Method.'' \emph{Journal of the American Statistical
Association} 116(536): 1789--1803.

Berger, Roger L. 1982. ``Multiparameter Hypothesis Testing and
Acceptance Sampling.'' \emph{Technometrics} 24(4): 295--300.

Bertrand, Marianne, Esther Duflo, and Sendhil Mullainathan. 2004. ``How
Much Should We Trust Differences-in-Differences Estimates?''
\emph{Quarterly Journal of Economics} 119(1): 249--275.

Borusyak, Kirill, Xavier Jaravel, and Jann Spiess. 2024. ``Revisiting
Event-Study Designs: Robust and Efficient Estimation.'' \emph{Review of
Economic Studies} 91(6): 3253--3285.

Box, George E. P. 1979. ``Robustness in the Strategy of Scientific Model
Building.'' In \emph{Robustness in Statistics}, edited by Robert L.
Launer and Graham N. Wilkinson, 201--236. New York: Academic Press.

Box, George E. P., and David R. Cox. 1964. ``An Analysis of
Transformations.'' \emph{Journal of the Royal Statistical Society,
Series B} 26(2): 211--252.

Brodeur, Abel, Nikolai Cook, and Anthony Heyes. 2020. ``Methods Matter:
p-Hacking and Publication Bias in Causal Analysis in Economics.''
\emph{American Economic Review} 110(11): 3634--3660.
\url{https://doi.org/10.1257/aer.20190687}.

Callaway, Brantly, and Pedro H. C. Sant'Anna. 2021.
``Difference-in-Differences with Multiple Time Periods.'' \emph{Journal
of Econometrics} 225(2): 200--230.

Card, David, and Alan B. Krueger. 1994. ``Minimum Wages and Employment:
A Case Study of the Fast-Food Industry in New Jersey and Pennsylvania.''
\emph{American Economic Review} 84(4): 772--793.

Card, David, and Alan B. Krueger. 2000. ``Minimum Wages and Employment:
A Case Study of the Fast-Food Industry in New Jersey and Pennsylvania:
Reply.'' \emph{American Economic Review} 90(5): 1397--1420.

Chen, Jiafeng, and Jonathan Roth. 2024. ``Logs with Zeros? Some Problems
and Solutions.'' \emph{Quarterly Journal of Economics} 139(2): 891--936.

Ciani, Emanuele, and Paul Fisher. 2019. ``Dif-in-Dif Estimators of
Multiplicative Treatment Effects.'' \emph{Journal of Econometric
Methods} 8(1). \url{https://doi.org/10.1515/jem-2016-0011}.

Conley, Timothy G., and Christopher R. Taber. 2011. ``Inference with
`Difference in Differences' with a Small Number of Policy Changes.''
\emph{Review of Economics and Statistics} 93(1): 113--125.

Currie, Janet, Henrik Kleven, and Esmée Zwiers. 2020. ``Technology and
Big Data Are Changing Economics: Mining Text to Track Methods.''
\emph{AEA Papers and Proceedings} 110: 42--48.
\url{https://doi.org/10.1257/pandp.20201058}.

de Chaisemartin, Clément, and Xavier D'Haultfœuille. 2020. ``Two-Way
Fixed Effects Estimators with Heterogeneous Treatment Effects.''
\emph{American Economic Review} 110(9): 2964--2996.

Ferman, Bruno, and Cristine Pinto. 2019. ``Inference in
Differences-in-Differences with Few Treated Groups and
Heteroskedasticity.'' \emph{Review of Economics and Statistics} 101(3):
452--467.

Ferman, Bruno, Cristine Pinto, and Vitor Possebom. 2020. ``Cherry
Picking with Synthetic Controls.'' \emph{Journal of Policy Analysis and
Management} 39(2): 510--532.

Goldsmith-Pinkham, Paul. 2026. ``Tracking the Credibility Revolution
across Fields.'' NBER Working Paper 35051. Earlier version:
arXiv:2405.20604, 2024.

Goodman-Bacon, Andrew. 2021. ``Difference-in-Differences with Variation
in Treatment Timing.'' \emph{Journal of Econometrics} 225(2): 254--277.

Kahn-Lang, Ariella, and Kevin Lang. 2020. ``The Promise and Pitfalls of
Differences-in-Differences: Reflections on 16 and Pregnant and Other
Applications.'' \emph{Journal of Business \& Economic Statistics} 38(3):
613--620.

Karlin, Samuel. 1968. \emph{Total Positivity}, Vol. 1. Stanford, CA:
Stanford University Press.

Karlin, Samuel, and Herman Rubin. 1956. ``The Theory of Decision
Procedures for Distributions with Monotone Likelihood Ratio.''
\emph{Annals of Mathematical Statistics} 27(2): 272--299.

Manski, Charles F., and John V. Pepper. 2018. ``How Do Right-to-Carry
Laws Affect Crime Rates? Coping with Ambiguity Using Bounded-Variation
Assumptions.'' \emph{Review of Economics and Statistics} 100(2):
232--244.

McCloskey, Deirdre N., and Stephen T. Ziliak. 1996. ``The Standard Error
of Regressions.'' \emph{Journal of Economic Literature} 34(1): 97--114.

Milgrom, Paul, and Chris Shannon. 1994. ``Monotone Comparative
Statics.'' \emph{Econometrica} 62(1): 157--180.

Mullahy, John, and Edward C. Norton. 2024. ``Why Transform Y? The
Pitfalls of Transformed Regressions with a Mass at Zero.'' \emph{Oxford
Bulletin of Economics and Statistics} 86(2): 417--447.

Neumark, David, and William Wascher. 2000. ``Minimum Wages and
Employment: A Case Study of the Fast-Food Industry in New Jersey and
Pennsylvania: Comment.'' \emph{American Economic Review} 90(5):
1362--1396.

Rambachan, Ashesh, and Jonathan Roth. 2023. ``A More Credible Approach
to Parallel Trends.'' \emph{Review of Economic Studies} 90(5):
2555--2591.

Rosenbaum, Paul R. 2010. \emph{Design of Observational Studies}. New
York: Springer.

Roth, Jonathan. 2022. ``Pretest with Caution: Event-Study Estimates
after Testing for Parallel Trends.'' \emph{American Economic Review:
Insights} 4(3): 305--322.

Roth, Jonathan, and Pedro H. C. Sant'Anna. 2023. ``When Is Parallel
Trends Sensitive to Functional Form?'' \emph{Econometrica} 91(2):
737--747.

Ryu, Keunkwan. 2026a. ``Generalized Difference-in-Differences: Honest DiD on Two Axes, and Its Regularization Counterpart.'' Working paper, Seoul
National University.

Ryu, Keunkwan. 2026b. ``Generalized Difference-in-Differences in
Practice: A Robustness Audit of Published Studies.'' Working paper,
Seoul National University.

Ryu, Keunkwan. 2026d. ``Generalized Difference-in-Differences with
Synthetic Controls: Fitting the Weights without Weakening the
Placebos.'' Working paper, Seoul National University.

Ryu, Keunkwan. 2026e. ``Staggered Adoption with Placebos on Both Axes: A
Placebo Control Group for Cohort-Time Estimators.'' Working paper, Seoul
National University.

Santos Silva, J. M. C., and Silvana Tenreyro. 2006. ``The Log of
Gravity.'' \emph{Review of Economics and Statistics} 88(4): 641--658.

Simonsohn, Uri, Joseph P. Simmons, and Leif D. Nelson. 2020.
``Specification Curve Analysis.'' \emph{Nature Human Behaviour} 4(11):
1208--1214.

Sun, Liyang, and Sarah Abraham. 2021. ``Estimating Dynamic Treatment
Effects in Event Studies with Heterogeneous Treatment Effects.''
\emph{Journal of Econometrics} 225(2): 175--199.

Wooldridge, Jeffrey M. 2023. ``Simple Approaches to Nonlinear
Difference-in-Differences with Panel Data.'' \emph{Econometrics Journal}
26(3): C31--C66.

\end{document}